\pdfoutput=1
\documentclass[conference]{IEEEtran}
\renewcommand\paragraph[1]{\par\vspace{0.8ex plus .3ex}\noindent\textbf{#1}\enspace\ignorespaces}
\usepackage[utf8]{inputenc}
\usepackage{graphicx}
\usepackage{booktabs}
\usepackage{array}
\usepackage{amsmath}
\usepackage{amssymb}
\usepackage{tikz}
\usetikzlibrary{arrows.meta,positioning,fit}
\usepackage{cite}
\usepackage{float}
\usepackage[hidelinks]{hyperref}
\usepackage{orcidlink}
\usepackage{enumitem}
\usepackage[export]{adjustbox}
\newcommand{\fit}[1]{\adjustbox{max width=\linewidth}{#1}}
\setlist{nosep,leftmargin=1.2em}
\definecolor{todo}{HTML}{C0392B}

\makeatletter
\DeclareRobustCommand{\V}[1]{\ifcsname v4@#1\endcsname\csname v4@#1\endcsname
  \else\textcolor{todo}{[?\,\detokenize{#1}]}\fi}
\makeatother

\newcounter{openitem}
\makeatletter
\gdef\openlist{}
\DeclareRobustCommand{\todo}[1]{\refstepcounter{openitem}%
  \textsuperscript{\textcolor{todo}{\sffamily\bfseries O\theopenitem}}%
  \xdef\openlist{\unexpanded\expandafter{\openlist}%
    \noexpand\item[O\theopenitem]\unexpanded{#1}}}
\makeatother
\newcommand{\disc}[1]{#1}
\newcommand{\sigprog}{\sigma_{\mathrm{prog}}}
\newcommand{\sigread}{\sigma_{\mathrm{read}}}
\newcommand{\Rp}{R_p}
\expandafter\def\csname v4@count.big.have\endcsname{20}
\expandafter\def\csname v4@count.big.survive\endcsname{19}
\expandafter\def\csname v4@count.h1.have\endcsname{70}
\expandafter\def\csname v4@count.h1.holds\endcsname{4}
\expandafter\def\csname v4@count.h1src.dacsmaller\endcsname{25}
\expandafter\def\csname v4@count.h1src.have\endcsname{35}
\expandafter\def\csname v4@count.h2dac.holds\endcsname{5}
\expandafter\def\csname v4@count.h2dac.total\endcsname{5}
\expandafter\def\csname v4@count.h3e.have\endcsname{7}
\expandafter\def\csname v4@count.h3e.recovers\endcsname{2}
\expandafter\def\csname v4@count.h4.fefet_v2_src.off.equivalent\endcsname{14}
\expandafter\def\csname v4@count.h4.fefet_v2_src.off.have\endcsname{14}
\expandafter\def\csname v4@count.h4.fefet_v2_src.on.equivalent\endcsname{14}
\expandafter\def\csname v4@count.h4.fefet_v2_src.on.have\endcsname{14}
\expandafter\def\csname v4@count.h4.pcm_v2_src.on.have\endcsname{14}
\expandafter\def\csname v4@count.stress.floor\endcsname{21}
\expandafter\def\csname v4@count.stress.total\endcsname{21}
\expandafter\def\csname v4@dose.dr.fefet_v2\endcsname{0.00}
\expandafter\def\csname v4@dose.dr.fefet_v2_read0003\endcsname{1.01}
\expandafter\def\csname v4@dose.dr.fefet_v2_read000625\endcsname{1.00}
\expandafter\def\csname v4@dose.dr.fefet_v2_read00125\endcsname{0.97}
\expandafter\def\csname v4@dose.dr.fefet_v2_read0025\endcsname{0.83}
\expandafter\def\csname v4@dose.dr.fefet_v2_read005\endcsname{0.00}
\expandafter\def\csname v4@dose.dr.fefet_v2_read0075\endcsname{0.00}
\expandafter\def\csname v4@dose.ll.fefet_v2\endcsname{0.01}
\expandafter\def\csname v4@dose.ll.fefet_v2_read0003\endcsname{0.94}
\expandafter\def\csname v4@dose.ll.fefet_v2_read000625\endcsname{0.96}
\expandafter\def\csname v4@dose.ll.fefet_v2_read00125\endcsname{0.93}
\expandafter\def\csname v4@dose.ll.fefet_v2_read0025\endcsname{0.93}
\expandafter\def\csname v4@dose.ll.fefet_v2_read005\endcsname{0.75}
\expandafter\def\csname v4@dose.ll.fefet_v2_read0075\endcsname{0.24}
\expandafter\def\csname v4@dose.q08.fefet_v2\endcsname{0.00}
\expandafter\def\csname v4@dose.q08.fefet_v2_read0003\endcsname{0.20}
\expandafter\def\csname v4@dose.q08.fefet_v2_read000625\endcsname{0.30}
\expandafter\def\csname v4@dose.q08.fefet_v2_read00125\endcsname{0.22}
\expandafter\def\csname v4@dose.q08.fefet_v2_read0025\endcsname{0.00}
\expandafter\def\csname v4@dose.q08.fefet_v2_read005\endcsname{0.01}
\expandafter\def\csname v4@dose.q08.fefet_v2_read0075\endcsname{0.01}
\expandafter\def\csname v4@dose.q2.fefet_v2\endcsname{0.00}
\expandafter\def\csname v4@dose.q2.fefet_v2_read0003\endcsname{0.84}
\expandafter\def\csname v4@dose.q2.fefet_v2_read000625\endcsname{0.83}
\expandafter\def\csname v4@dose.q2.fefet_v2_read00125\endcsname{0.77}
\expandafter\def\csname v4@dose.q2.fefet_v2_read0025\endcsname{0.02}
\expandafter\def\csname v4@dose.q2.fefet_v2_read005\endcsname{0.00}
\expandafter\def\csname v4@dose.q2.fefet_v2_read0075\endcsname{0.00}
\expandafter\def\csname v4@dose.q4.fefet_v2\endcsname{0.00}
\expandafter\def\csname v4@dose.q4.fefet_v2_read0003\endcsname{0.97}
\expandafter\def\csname v4@dose.q4.fefet_v2_read000625\endcsname{0.97}
\expandafter\def\csname v4@dose.q4.fefet_v2_read00125\endcsname{0.97}
\expandafter\def\csname v4@dose.q4.fefet_v2_read0025\endcsname{0.66}
\expandafter\def\csname v4@dose.q4.fefet_v2_read005\endcsname{0.00}
\expandafter\def\csname v4@dose.q4.fefet_v2_read0075\endcsname{0.00}
\expandafter\def\csname v4@dose.q7.fefet_v2\endcsname{0.00}
\expandafter\def\csname v4@dose.q7.fefet_v2_read0003\endcsname{0.95}
\expandafter\def\csname v4@dose.q7.fefet_v2_read000625\endcsname{0.97}
\expandafter\def\csname v4@dose.q7.fefet_v2_read00125\endcsname{0.96}
\expandafter\def\csname v4@dose.q7.fefet_v2_read0025\endcsname{0.93}
\expandafter\def\csname v4@dose.q7.fefet_v2_read005\endcsname{0.47}
\expandafter\def\csname v4@dose.q7.fefet_v2_read0075\endcsname{0.00}
\expandafter\def\csname v4@dose.q9.fefet_v2\endcsname{0.00}
\expandafter\def\csname v4@dose.q9.fefet_v2_read0003\endcsname{0.99}
\expandafter\def\csname v4@dose.q9.fefet_v2_read000625\endcsname{0.99}
\expandafter\def\csname v4@dose.q9.fefet_v2_read00125\endcsname{0.99}
\expandafter\def\csname v4@dose.q9.fefet_v2_read0025\endcsname{0.90}
\expandafter\def\csname v4@dose.q9.fefet_v2_read005\endcsname{0.00}
\expandafter\def\csname v4@dose.q9.fefet_v2_read0075\endcsname{0.00}
\expandafter\def\csname v4@gpp.q08.attn_full\endcsname{0.07}
\expandafter\def\csname v4@gpp.q08.attn_linear\endcsname{0.09}
\expandafter\def\csname v4@gpp.q08.head\endcsname{0.01}
\expandafter\def\csname v4@gpp.q08.mlp\endcsname{0.39}
\expandafter\def\csname v4@gpp.q2.attn_full\endcsname{0.79}
\expandafter\def\csname v4@gpp.q2.attn_linear\endcsname{1.18}
\expandafter\def\csname v4@gpp.q2.head\endcsname{0.05}
\expandafter\def\csname v4@gpp.q2.mlp\endcsname{1.44}
\expandafter\def\csname v4@gpp.q4.attn_full\endcsname{1.87}
\expandafter\def\csname v4@gpp.q4.attn_linear\endcsname{0.69}
\expandafter\def\csname v4@gpp.q4.head\endcsname{0.15}
\expandafter\def\csname v4@gpp.q4.mlp\endcsname{0.55}
\expandafter\def\csname v4@gpp.q9.attn_full\endcsname{0.85}
\expandafter\def\csname v4@gpp.q9.attn_linear\endcsname{0.32}
\expandafter\def\csname v4@gpp.q9.head\endcsname{0.05}
\expandafter\def\csname v4@gpp.q9.mlp\endcsname{0.14}
\expandafter\def\csname v4@h3a.q08.analog\endcsname{0.00 (0.00--0.01)}
\expandafter\def\csname v4@h3a.q08.attn_full\endcsname{0.01 (0.00--0.02)}
\expandafter\def\csname v4@h3a.q08.attn_linear\endcsname{0.03 (0.01--0.05)}
\expandafter\def\csname v4@h3a.q08.head\endcsname{0.01 (0.00--0.02)}
\expandafter\def\csname v4@h3a.q08.mlp\endcsname{0.14 (0.11--0.16)}
\expandafter\def\csname v4@h3a.q2.analog\endcsname{0.02 (0.01--0.04)}
\expandafter\def\csname v4@h3a.q2.attn_full\endcsname{0.05 (0.03--0.06)}
\expandafter\def\csname v4@h3a.q2.attn_linear\endcsname{0.27 (0.23--0.30)}
\expandafter\def\csname v4@h3a.q2.head\endcsname{0.03 (0.01--0.06)}
\expandafter\def\csname v4@h3a.q2.mlp\endcsname{0.72 (0.68--0.76)}
\expandafter\def\csname v4@h3a.q4.analog\endcsname{0.66 (0.62--0.69)}
\expandafter\def\csname v4@h3a.q4.attn_full\endcsname{0.79 (0.76--0.82)}
\expandafter\def\csname v4@h3a.q4.attn_linear\endcsname{0.82 (0.79--0.85)}
\expandafter\def\csname v4@h3a.q4.head\endcsname{0.68 (0.65--0.71)}
\expandafter\def\csname v4@h3a.q4.mlp\endcsname{0.95 (0.93--0.97)}
\expandafter\def\csname v4@h3a.q9.analog\endcsname{0.90 (0.87--0.92)}
\expandafter\def\csname v4@h3a.q9.attn_full\endcsname{0.95 (0.93--0.97)}
\expandafter\def\csname v4@h3a.q9.attn_linear\endcsname{0.96 (0.95--0.98)}
\expandafter\def\csname v4@h3a.q9.head\endcsname{0.91 (0.88--0.93)}
\expandafter\def\csname v4@h3a.q9.mlp\endcsname{0.98 (0.97--1.00)}
\expandafter\def\csname v4@h3ar.q2.analog\endcsname{0.02}
\expandafter\def\csname v4@h3ar.q4.analog\endcsname{0.66}
\expandafter\def\csname v4@h3ar.q4.attn_full\endcsname{0.79}
\expandafter\def\csname v4@h4.ll.pcm_v2_src.fresh\endcsname{0.90}
\expandafter\def\csname v4@h4.q7.pcm_v2_src.fresh\endcsname{0.93}
\expandafter\def\csname v4@knee.dr.adc.analog\endcsname{4.40 (4.35--4.45)}
\expandafter\def\csname v4@knee.dr.adc.diff\endcsname{n.d.}
\expandafter\def\csname v4@knee.dr.adc.fq\endcsname{$<$4}
\expandafter\def\csname v4@knee.dr.adc.h\endcsname{not testable}
\expandafter\def\csname v4@knee.dr.dac.analog\endcsname{6.16 (6.11--6.21)}
\expandafter\def\csname v4@knee.dr.dac.diff\endcsname{+0.23 (+0.16 to +0.29)}
\expandafter\def\csname v4@knee.dr.dac.fq\endcsname{5.93 (5.90--5.98)}
\expandafter\def\csname v4@knee.dr.dac.h\endcsname{holds}
\expandafter\def\csname v4@knee.ll.adc.analog\endcsname{4.16 (4.05--4.28)}
\expandafter\def\csname v4@knee.ll.adc.diff\endcsname{n.d.}
\expandafter\def\csname v4@knee.ll.adc.fq\endcsname{$<$4}
\expandafter\def\csname v4@knee.ll.adc.h\endcsname{not testable}
\expandafter\def\csname v4@knee.ll.dac.analog\endcsname{5.91 (5.86--5.95)}
\expandafter\def\csname v4@knee.ll.dac.diff\endcsname{+0.54 (+0.47 to +0.62)}
\expandafter\def\csname v4@knee.ll.dac.fq\endcsname{5.37 (5.29--5.43)}
\expandafter\def\csname v4@knee.ll.dac.h\endcsname{holds}
\expandafter\def\csname v4@knee.q4.adc.analog\endcsname{4.39 (4.35--4.44)}
\expandafter\def\csname v4@knee.q4.adc.diff\endcsname{n.d.}
\expandafter\def\csname v4@knee.q4.adc.fq\endcsname{$<$4}
\expandafter\def\csname v4@knee.q4.adc.h\endcsname{not testable}
\expandafter\def\csname v4@knee.q4.dac.analog\endcsname{6.33 (6.27--6.38)}
\expandafter\def\csname v4@knee.q4.dac.diff\endcsname{+0.52 (+0.44 to +0.58)}
\expandafter\def\csname v4@knee.q4.dac.fq\endcsname{5.81 (5.77--5.86)}
\expandafter\def\csname v4@knee.q4.dac.h\endcsname{holds}
\expandafter\def\csname v4@knee.q7.adc.analog\endcsname{$<$4}
\expandafter\def\csname v4@knee.q7.adc.diff\endcsname{n.d.}
\expandafter\def\csname v4@knee.q7.adc.fq\endcsname{$<$4}
\expandafter\def\csname v4@knee.q7.adc.h\endcsname{not testable}
\expandafter\def\csname v4@knee.q7.dac.analog\endcsname{5.89 (5.87--5.96)}
\expandafter\def\csname v4@knee.q7.dac.diff\endcsname{+0.03 (-0.05 to +0.10)}
\expandafter\def\csname v4@knee.q7.dac.fq\endcsname{5.86 (5.84--5.94)}
\expandafter\def\csname v4@knee.q7.dac.h\endcsname{holds}
\expandafter\def\csname v4@knee.q9.adc.analog\endcsname{4.74 (4.69--4.83)}
\expandafter\def\csname v4@knee.q9.adc.diff\endcsname{n.d.}
\expandafter\def\csname v4@knee.q9.adc.fq\endcsname{$<$4}
\expandafter\def\csname v4@knee.q9.adc.h\endcsname{not testable}
\expandafter\def\csname v4@knee.q9.dac.analog\endcsname{6.82 (6.78--6.92)}
\expandafter\def\csname v4@knee.q9.dac.diff\endcsname{+0.15 (+0.01 to +0.27)}
\expandafter\def\csname v4@knee.q9.dac.fq\endcsname{6.67 (6.60--6.80)}
\expandafter\def\csname v4@knee.q9.dac.h\endcsname{holds}
\expandafter\def\csname v4@max.dac6\endcsname{0.68}
\expandafter\def\csname v4@max.h2dac.diff\endcsname{0.54}
\expandafter\def\csname v4@meta.answers\endcsname{782\,247}
\expandafter\def\csname v4@meta.cells\endcsname{568}
\expandafter\def\csname v4@meta.gpuh\endcsname{11\,130}
\expandafter\def\csname v4@meta.invalid\endcsname{0}
\expandafter\def\csname v4@meta.nboot\endcsname{10\,000}
\expandafter\def\csname v4@meta.runs\endcsname{1\,509}
\expandafter\def\csname v4@min.h2dac.diff\endcsname{0.03}
\expandafter\def\csname v4@range.adcknee\endcsname{4.2--4.7}
\expandafter\def\csname v4@range.dacknee\endcsname{5.9--6.8}
\expandafter\def\csname v4@range.h1.adcloss\endcsname{-0.02 to +0.10}
\expandafter\def\csname v4@ret.q08.cmos\endcsname{0.02}
\expandafter\def\csname v4@ret.q08.cmos_src\endcsname{0.38}
\expandafter\def\csname v4@ret.q08.fefet_v2\endcsname{0.00}
\expandafter\def\csname v4@ret.q08.fefet_v2_src\endcsname{0.09}
\expandafter\def\csname v4@ret.q08.pcm_v2\endcsname{0.00}
\expandafter\def\csname v4@ret.q08.pcm_v2_src\endcsname{0.01}
\expandafter\def\csname v4@ret.q08.reram_v2\endcsname{0.00}
\expandafter\def\csname v4@ret.q08.reram_v2_src\endcsname{0.23}
\expandafter\def\csname v4@ret.q08.sram\endcsname{0.06}
\expandafter\def\csname v4@ret.q08.sram_src\endcsname{0.37}
\expandafter\def\csname v4@ret.q2.cmos\endcsname{0.00}
\expandafter\def\csname v4@ret.q2.cmos_src\endcsname{0.87}
\expandafter\def\csname v4@ret.q2.fefet_v2\endcsname{0.00}
\expandafter\def\csname v4@ret.q2.fefet_v2_src\endcsname{0.56}
\expandafter\def\csname v4@ret.q2.pcm_v2\endcsname{0.00}
\expandafter\def\csname v4@ret.q2.pcm_v2_src\endcsname{0.00}
\expandafter\def\csname v4@ret.q2.reram_v2\endcsname{0.00}
\expandafter\def\csname v4@ret.q2.reram_v2_src\endcsname{0.76}
\expandafter\def\csname v4@ret.q2.sram\endcsname{0.48}
\expandafter\def\csname v4@ret.q2.sram_src\endcsname{0.86}
\expandafter\def\csname v4@ret.q4.cmos\endcsname{0.01}
\expandafter\def\csname v4@ret.q4.cmos_src\endcsname{0.98}
\expandafter\def\csname v4@ret.q4.fefet_v2\endcsname{0.00}
\expandafter\def\csname v4@ret.q4.fefet_v2_src\endcsname{0.93}
\expandafter\def\csname v4@ret.q4.pcm_v2\endcsname{0.00}
\expandafter\def\csname v4@ret.q4.pcm_v2_src\endcsname{0.00}
\expandafter\def\csname v4@ret.q4.reram_v2\endcsname{0.00}
\expandafter\def\csname v4@ret.q4.reram_v2_src\endcsname{0.96}
\expandafter\def\csname v4@ret.q4.sram\endcsname{0.92}
\expandafter\def\csname v4@ret.q4.sram_src\endcsname{0.98}
\expandafter\def\csname v4@ret.q7.cmos\endcsname{0.54}
\expandafter\def\csname v4@ret.q7.cmos_src\endcsname{0.97}
\expandafter\def\csname v4@ret.q7.fefet_v2\endcsname{0.00}
\expandafter\def\csname v4@ret.q7.fefet_v2_src\endcsname{0.95}
\expandafter\def\csname v4@ret.q7.pcm_v2\endcsname{0.00}
\expandafter\def\csname v4@ret.q7.pcm_v2_src\endcsname{0.55}
\expandafter\def\csname v4@ret.q7.reram_v2\endcsname{0.00}
\expandafter\def\csname v4@ret.q7.reram_v2_src\endcsname{0.96}
\expandafter\def\csname v4@ret.q7.sram\endcsname{0.95}
\expandafter\def\csname v4@ret.q7.sram_src\endcsname{0.97}
\expandafter\def\csname v4@ret.q9.cmos\endcsname{0.00}
\expandafter\def\csname v4@ret.q9.cmos_src\endcsname{1.00}
\expandafter\def\csname v4@ret.q9.fefet_v2\endcsname{0.00}
\expandafter\def\csname v4@ret.q9.fefet_v2_src\endcsname{0.98}
\expandafter\def\csname v4@ret.q9.pcm_v2\endcsname{0.00}
\expandafter\def\csname v4@ret.q9.pcm_v2_src\endcsname{0.00}
\expandafter\def\csname v4@ret.q9.reram_v2\endcsname{0.00}
\expandafter\def\csname v4@ret.q9.reram_v2_src\endcsname{0.98}
\expandafter\def\csname v4@ret.q9.sram\endcsname{0.98}
\expandafter\def\csname v4@ret.q9.sram_src\endcsname{1.00}
\expandafter\def\csname v4@retci.q9.fefet_v2_src\endcsname{0.98 (0.97--1.00)}
\expandafter\def\csname v4@retci.q9.reram_v2_src\endcsname{0.98 (0.96--0.99)}
\expandafter\def\csname v4@retci.q9.sram_src\endcsname{1.00 (0.98--1.01)}
\expandafter\def\csname v4@sec.arc.q08.cmos\endcsname{0.06}
\expandafter\def\csname v4@sec.arc.q08.cmos_src\endcsname{0.62}
\expandafter\def\csname v4@sec.arc.q08.fefet_v2\endcsname{0.04}
\expandafter\def\csname v4@sec.arc.q08.fefet_v2_src\endcsname{0.40}
\expandafter\def\csname v4@sec.arc.q08.pcm_v2\endcsname{-0.11}
\expandafter\def\csname v4@sec.arc.q08.pcm_v2_src\endcsname{0.09}
\expandafter\def\csname v4@sec.arc.q08.reram_v2\endcsname{-0.05}
\expandafter\def\csname v4@sec.arc.q08.reram_v2_src\endcsname{0.61}
\expandafter\def\csname v4@sec.arc.q08.sram\endcsname{0.35}
\expandafter\def\csname v4@sec.arc.q08.sram_src\endcsname{0.70}
\expandafter\def\csname v4@sec.arc.q2.cmos\endcsname{-0.03}
\expandafter\def\csname v4@sec.arc.q2.cmos_src\endcsname{0.80}
\expandafter\def\csname v4@sec.arc.q2.fefet_v2\endcsname{0.07}
\expandafter\def\csname v4@sec.arc.q2.fefet_v2_src\endcsname{0.57}
\expandafter\def\csname v4@sec.arc.q2.pcm_v2\endcsname{0.00}
\expandafter\def\csname v4@sec.arc.q2.pcm_v2_src\endcsname{-0.14}
\expandafter\def\csname v4@sec.arc.q2.reram_v2\endcsname{0.06}
\expandafter\def\csname v4@sec.arc.q2.reram_v2_src\endcsname{0.69}
\expandafter\def\csname v4@sec.arc.q2.sram\endcsname{0.57}
\expandafter\def\csname v4@sec.arc.q2.sram_src\endcsname{0.84}
\expandafter\def\csname v4@sec.arc.q4.cmos\endcsname{0.05}
\expandafter\def\csname v4@sec.arc.q4.cmos_src\endcsname{0.86}
\expandafter\def\csname v4@sec.arc.q4.fefet_v2\endcsname{0.05}
\expandafter\def\csname v4@sec.arc.q4.fefet_v2_src\endcsname{0.66}
\expandafter\def\csname v4@sec.arc.q4.pcm_v2\endcsname{0.05}
\expandafter\def\csname v4@sec.arc.q4.pcm_v2_src\endcsname{-0.07}
\expandafter\def\csname v4@sec.arc.q4.reram_v2\endcsname{0.04}
\expandafter\def\csname v4@sec.arc.q4.reram_v2_src\endcsname{0.77}
\expandafter\def\csname v4@sec.arc.q4.sram\endcsname{0.61}
\expandafter\def\csname v4@sec.arc.q4.sram_src\endcsname{0.81}
\expandafter\def\csname v4@sec.arc.q7.cmos\endcsname{0.50}
\expandafter\def\csname v4@sec.arc.q7.cmos_src\endcsname{0.96}
\expandafter\def\csname v4@sec.arc.q7.fefet_v2\endcsname{0.04}
\expandafter\def\csname v4@sec.arc.q7.fefet_v2_src\endcsname{0.93}
\expandafter\def\csname v4@sec.arc.q7.pcm_v2\endcsname{0.00}
\expandafter\def\csname v4@sec.arc.q7.pcm_v2_src\endcsname{0.47}
\expandafter\def\csname v4@sec.arc.q7.reram_v2\endcsname{-0.01}
\expandafter\def\csname v4@sec.arc.q7.reram_v2_src\endcsname{0.95}
\expandafter\def\csname v4@sec.arc.q7.sram\endcsname{0.87}
\expandafter\def\csname v4@sec.arc.q7.sram_src\endcsname{0.95}
\expandafter\def\csname v4@sec.arc.q9.cmos\endcsname{-0.05}
\expandafter\def\csname v4@sec.arc.q9.cmos_src\endcsname{0.90}
\expandafter\def\csname v4@sec.arc.q9.fefet_v2\endcsname{0.05}
\expandafter\def\csname v4@sec.arc.q9.fefet_v2_src\endcsname{0.85}
\expandafter\def\csname v4@sec.arc.q9.pcm_v2\endcsname{0.11}
\expandafter\def\csname v4@sec.arc.q9.pcm_v2_src\endcsname{0.05}
\expandafter\def\csname v4@sec.arc.q9.reram_v2\endcsname{0.09}
\expandafter\def\csname v4@sec.arc.q9.reram_v2_src\endcsname{0.93}
\expandafter\def\csname v4@sec.arc.q9.sram\endcsname{0.80}
\expandafter\def\csname v4@sec.arc.q9.sram_src\endcsname{0.92}
\expandafter\def\csname v4@sec.ifeval.q08.cmos\endcsname{0.17}
\expandafter\def\csname v4@sec.ifeval.q08.cmos_src\endcsname{0.64}
\expandafter\def\csname v4@sec.ifeval.q08.fefet_v2\endcsname{0.19}
\expandafter\def\csname v4@sec.ifeval.q08.fefet_v2_src\endcsname{0.45}
\expandafter\def\csname v4@sec.ifeval.q08.pcm_v2\endcsname{0.20}
\expandafter\def\csname v4@sec.ifeval.q08.pcm_v2_src\endcsname{0.16}
\expandafter\def\csname v4@sec.ifeval.q08.reram_v2\endcsname{0.19}
\expandafter\def\csname v4@sec.ifeval.q08.reram_v2_src\endcsname{0.53}
\expandafter\def\csname v4@sec.ifeval.q08.sram\endcsname{0.42}
\expandafter\def\csname v4@sec.ifeval.q08.sram_src\endcsname{0.70}
\expandafter\def\csname v4@sec.ifeval.q2.cmos\endcsname{0.12}
\expandafter\def\csname v4@sec.ifeval.q2.cmos_src\endcsname{0.87}
\expandafter\def\csname v4@sec.ifeval.q2.fefet_v2\endcsname{0.16}
\expandafter\def\csname v4@sec.ifeval.q2.fefet_v2_src\endcsname{0.59}
\expandafter\def\csname v4@sec.ifeval.q2.pcm_v2\endcsname{0.14}
\expandafter\def\csname v4@sec.ifeval.q2.pcm_v2_src\endcsname{0.12}
\expandafter\def\csname v4@sec.ifeval.q2.reram_v2\endcsname{0.15}
\expandafter\def\csname v4@sec.ifeval.q2.reram_v2_src\endcsname{0.76}
\expandafter\def\csname v4@sec.ifeval.q2.sram\endcsname{0.54}
\expandafter\def\csname v4@sec.ifeval.q2.sram_src\endcsname{0.88}
\expandafter\def\csname v4@sec.ifeval.q4.cmos\endcsname{0.09}
\expandafter\def\csname v4@sec.ifeval.q4.cmos_src\endcsname{0.88}
\expandafter\def\csname v4@sec.ifeval.q4.fefet_v2\endcsname{0.12}
\expandafter\def\csname v4@sec.ifeval.q4.fefet_v2_src\endcsname{0.76}
\expandafter\def\csname v4@sec.ifeval.q4.pcm_v2\endcsname{0.13}
\expandafter\def\csname v4@sec.ifeval.q4.pcm_v2_src\endcsname{0.09}
\expandafter\def\csname v4@sec.ifeval.q4.reram_v2\endcsname{0.13}
\expandafter\def\csname v4@sec.ifeval.q4.reram_v2_src\endcsname{0.83}
\expandafter\def\csname v4@sec.ifeval.q4.sram\endcsname{0.74}
\expandafter\def\csname v4@sec.ifeval.q4.sram_src\endcsname{0.87}
\expandafter\def\csname v4@sec.ifeval.q7.cmos\endcsname{0.64}
\expandafter\def\csname v4@sec.ifeval.q7.cmos_src\endcsname{0.99}
\expandafter\def\csname v4@sec.ifeval.q7.fefet_v2\endcsname{0.12}
\expandafter\def\csname v4@sec.ifeval.q7.fefet_v2_src\endcsname{0.96}
\expandafter\def\csname v4@sec.ifeval.q7.pcm_v2\endcsname{0.14}
\expandafter\def\csname v4@sec.ifeval.q7.pcm_v2_src\endcsname{0.62}
\expandafter\def\csname v4@sec.ifeval.q7.reram_v2\endcsname{0.14}
\expandafter\def\csname v4@sec.ifeval.q7.reram_v2_src\endcsname{0.94}
\expandafter\def\csname v4@sec.ifeval.q7.sram\endcsname{0.97}
\expandafter\def\csname v4@sec.ifeval.q7.sram_src\endcsname{0.98}
\expandafter\def\csname v4@sec.ifeval.q9.cmos\endcsname{0.09}
\expandafter\def\csname v4@sec.ifeval.q9.cmos_src\endcsname{0.94}
\expandafter\def\csname v4@sec.ifeval.q9.fefet_v2\endcsname{0.11}
\expandafter\def\csname v4@sec.ifeval.q9.fefet_v2_src\endcsname{0.91}
\expandafter\def\csname v4@sec.ifeval.q9.pcm_v2\endcsname{0.12}
\expandafter\def\csname v4@sec.ifeval.q9.pcm_v2_src\endcsname{0.12}
\expandafter\def\csname v4@sec.ifeval.q9.reram_v2\endcsname{0.12}
\expandafter\def\csname v4@sec.ifeval.q9.reram_v2_src\endcsname{0.89}
\expandafter\def\csname v4@sec.ifeval.q9.sram\endcsname{0.92}
\expandafter\def\csname v4@sec.ifeval.q9.sram_src\endcsname{0.95}
\expandafter\def\csname v4@share.q08.attn_full\endcsname{6}
\expandafter\def\csname v4@share.q08.attn_linear\endcsname{25}
\expandafter\def\csname v4@share.q08.head\endcsname{34}
\expandafter\def\csname v4@share.q08.mlp\endcsname{35}
\expandafter\def\csname v4@share.q2.attn_full\endcsname{5}
\expandafter\def\csname v4@share.q2.attn_linear\endcsname{20}
\expandafter\def\csname v4@share.q2.head\endcsname{27}
\expandafter\def\csname v4@share.q2.mlp\endcsname{48}
\expandafter\def\csname v4@share.q4.attn_full\endcsname{7}
\expandafter\def\csname v4@share.q4.attn_linear\endcsname{24}
\expandafter\def\csname v4@share.q4.head\endcsname{15}
\expandafter\def\csname v4@share.q4.mlp\endcsname{54}
\expandafter\def\csname v4@share.q9.attn_full\endcsname{6}
\expandafter\def\csname v4@share.q9.attn_linear\endcsname{20}
\expandafter\def\csname v4@share.q9.head\endcsname{13}
\expandafter\def\csname v4@share.q9.mlp\endcsname{61}
\expandafter\def\csname v4@twin.q08.fq_ref\endcsname{0.27}
\expandafter\def\csname v4@twin.q2.fq_ref\endcsname{0.82}
\expandafter\def\csname v4@twin.q7.fq_ref\endcsname{0.98}
\expandafter\def\csname v4@x50.dr\endcsname{2.84 (2.76--2.88)}
\expandafter\def\csname v4@x50.ll\endcsname{6.13 (5.97--6.30)}
\expandafter\def\csname v4@x50.q08\endcsname{undefined}
\expandafter\def\csname v4@x50.q2\endcsname{1.50 (1.44--1.57)}
\expandafter\def\csname v4@x50.q4\endcsname{2.67 (2.56--2.72)}
\expandafter\def\csname v4@x50.q7\endcsname{4.98 (4.95--5.00)}
\expandafter\def\csname v4@x50.q9\endcsname{2.84 (2.73--2.88)}
\expandafter\def\csname v4@x50snr.q2\endcsname{8.3 (8.0--8.7)}
\expandafter\def\csname v4@x50snr.q4\endcsname{4.1 (4.0--4.2)}
\expandafter\def\csname v4@x50snr.q9\endcsname{4.3 (4.3--4.5)}
\expandafter\def\csname v4@x90.dr\endcsname{2.38 (2.29--2.46)}
\expandafter\def\csname v4@x90.ll\endcsname{3.86 (3.01--4.31)}
\expandafter\def\csname v4@x90.q08\endcsname{undefined}
\expandafter\def\csname v4@x90.q2\endcsname{undefined}
\expandafter\def\csname v4@x90.q4\endcsname{2.09 (1.99--2.34)}
\expandafter\def\csname v4@x90.q7\endcsname{4.50 (4.35--4.58)}
\expandafter\def\csname v4@x90.q9\endcsname{2.50 (2.46--2.54)}

\newcommand{\TabModels}{%
\begin{tabular}{@{}lllrrrr@{}}\toprule
Model & Decoder & Decoding & Budget & Batch & Clean acc. & $R_p$ \\\midrule
Qwen3.5-0.8B & AR, hybrid attention & greedy & 8192 & 32 & 0.537 & 0.0168 \\
Qwen3.5-2B & AR, hybrid attention & greedy & 8176 & 16 & 0.808 & 0.0125 \\
Qwen3.5-4B & AR, hybrid attention & greedy & 995 & 16 & 0.921 & 0.0109 \\
Qwen3.5-9B & AR, hybrid attention & greedy & 2939 & 8 & 0.947 & 0.0123 \\
Qwen2.5-7B & AR, full attention & greedy & 522 & 8 & 0.908 & 0.0164 \\
Dream-7B & masked diffusion & $T{=}0.2$, top-$p$ 0.95 & 512 & 4 & 0.812 & 0.0145 \\
LLaDA-8B & masked diffusion & greedy & 256 & 4 & 0.725 & 0.0178 \\
\bottomrule\end{tabular}}
\newcommand{\TabPresets}{%
\begin{tabular}{@{}llrrrrrrl@{}}\toprule
Technology & Read noise & $\sigprog$ & $\sigread$ & SNR & cell bits & $\rho_\mathrm{stuck}$ & $\kappa$ & Drift / renorm. \\\midrule
SRAM & stress & 0.00 & 2.00 & 8.2 & 8$\times$1 & 0.000 & 0.000 & none \\
 & sourced & 0.00 & 0.33 & 49.8 & 8$\times$1 & 0.000 & 0.000 & none \\
CMOS & stress & 0.01 & 5.00 & 3.3 & 8$\times$1 & 0.000 & 0.025 & none \\
 & sourced & 0.01 & 0.55 & 29.9 & 8$\times$1 & 0.000 & 0.025 & none \\
FeFET & stress & 0.04 & 10.00 & 1.6 & 2$\times$4 & 0.002 & 0.010 & log-decade / every 1024 \\
 & sourced & 0.04 & 1.74 & 9.4 & 2$\times$4 & 0.002 & 0.010 & log-decade / every 1024 \\
ReRAM & stress & 0.03 & 15.00 & 1.1 & 2$\times$4 & 0.005 & 0.008 & none \\
 & sourced & 0.03 & 1.04 & 15.8 & 2$\times$4 & 0.005 & 0.008 & none \\
PCM & stress & 0.05 & 20.00 & 0.8 & 2$\times$4 & 0.003 & 0.005 & power law / every 128 \\
 & sourced & 0.05 & 2.50 & 6.6 & 2$\times$4 & 0.003 & 0.005 & power law / every 128 \\
\bottomrule\end{tabular}}
\newcommand{\TabSurvivalStress}{%
\begin{tabular}{@{}llllll@{}}\toprule
Model & SRAM & CMOS & FeFET & ReRAM & PCM \\\midrule
Qwen3.5-0.8B & 0.06 (0.04--0.07) F & 0.02 (0.00--0.03) F$^\ast$ & 0.00 (0.00--0.00) F$^\ast$ & 0.00 (0.00--0.00) F$^\ast$ & 0.00 (0.00--0.00) F$^\ast$ \\
Qwen3.5-2B & 0.48 (0.45--0.51) U & 0.00 (0.00--0.01) F$^\ast$ & 0.00 (0.00--0.00) F$^\ast$ & 0.00 (0.00--0.00) F$^\ast$ & 0.00 (0.00--0.00) F$^\ast$ \\
Qwen3.5-4B & 0.92 (0.89--0.94) U & 0.01 (0.00--0.02) F$^\ast$ & 0.00 (0.00--0.00) F$^\ast$ & 0.00 (0.00--0.00) F$^\ast$ & 0.00 (0.00--0.00) F$^\ast$ \\
Qwen3.5-9B & 0.98 (0.96--0.99) S & 0.00 (0.00--0.00) F$^\ast$ & 0.00 (0.00--0.00) F$^\ast$ & 0.00 (0.00--0.00) F$^\ast$ & 0.00 (0.00--0.00) F$^\ast$ \\
Qwen2.5-7B & 0.95 (0.94--0.97) S & 0.54 (0.51--0.57) D & 0.00 (0.00--0.00) F$^\ast$ & 0.00 (0.00--0.00) F$^\ast$ & 0.00 (0.00--0.00) F$^\ast$ \\
Dream-7B & 0.99 (0.96--1.02) S & 0.00 (0.00--0.01) F$^\ast$ & 0.00 (0.00--0.00) F$^\ast$ & 0.00 (0.00--0.00) F$^\ast$ & 0.00 (0.00--0.00) F$^\ast$ \\
LLaDA-8B & 0.96 (0.92--1.00) S & 0.77 (0.73--0.81) D & 0.01 (0.00--0.02) F$^\ast$ & 0.00 (0.00--0.00) F$^\ast$ & 0.00 (0.00--0.00) F$^\ast$ \\
\bottomrule\end{tabular}}
\newcommand{\TabSurvivalSourced}{%
\begin{tabular}{@{}llllll@{}}\toprule
Model & SRAM & CMOS & FeFET & ReRAM & PCM \\\midrule
Qwen3.5-0.8B & 0.37 (0.33--0.41) F & 0.38 (0.33--0.42) F & 0.09 (0.07--0.11) F & 0.23 (0.19--0.27) F & 0.01 (0.00--0.02) F$^\ast$ \\
Qwen3.5-2B & 0.86 (0.83--0.90) D & 0.87 (0.84--0.91) U & 0.56 (0.52--0.60) D & 0.76 (0.71--0.80) D & 0.00 (0.00--0.01) F$^\ast$ \\
Qwen3.5-4B & 0.98 (0.96--1.00) S & 0.98 (0.97--1.00) S & 0.93 (0.91--0.95) S & 0.96 (0.95--0.98) S & 0.00 (0.00--0.01) F$^\ast$ \\
Qwen3.5-9B & 1.00 (0.98--1.01) S & 1.00 (0.99--1.01) S & 0.98 (0.97--1.00) S & 0.98 (0.96--0.99) S & 0.00 (0.00--0.01) F$^\ast$ \\
Qwen2.5-7B & 0.97 (0.96--0.99) S & 0.97 (0.95--0.99) S & 0.95 (0.93--0.97) S & 0.96 (0.93--0.98) S & 0.55 (0.49--0.62) U \\
Dream-7B & 1.03 (1.00--1.06) S & 1.03 (1.00--1.06) S & 0.95 (0.92--0.98) S & 0.92 (0.88--0.96) U & 0.00 (0.00--0.01) F$^\ast$ \\
LLaDA-8B & 0.98 (0.94--1.02) S & 0.98 (0.94--1.03) S & 0.95 (0.91--0.99) S & 0.95 (0.91--0.99) S & 0.75 (0.70--0.80) D \\
\bottomrule\end{tabular}}
\newcommand{\TabDose}{%
\begin{tabular}{@{}lrrrrrrrll@{}}\toprule
& \multicolumn{7}{c}{$\sigread$ ($\times10^{-3}$)} & \multicolumn{2}{c}{crossing, $\sigread\times10^{3}$} \\\cmidrule(lr){2-8}\cmidrule(l){9-10}
Model & 0.3 & 0.625 & 1.25 & 2.5 & 5 & 7.5 & 10 & 50\,\% & 90\,\% \\\midrule
Qwen3.5-0.8B & \V{dose.q08.fefet_v2_read0003} & \V{dose.q08.fefet_v2_read000625} & \V{dose.q08.fefet_v2_read00125} & \V{dose.q08.fefet_v2_read0025} & \V{dose.q08.fefet_v2_read005} & \V{dose.q08.fefet_v2_read0075} & \V{dose.q08.fefet_v2} & \V{x50.q08} & \V{x90.q08} \\
Qwen3.5-2B & \V{dose.q2.fefet_v2_read0003} & \V{dose.q2.fefet_v2_read000625} & \V{dose.q2.fefet_v2_read00125} & \V{dose.q2.fefet_v2_read0025} & \V{dose.q2.fefet_v2_read005} & \V{dose.q2.fefet_v2_read0075} & \V{dose.q2.fefet_v2} & \V{x50.q2} & \V{x90.q2} \\
Qwen3.5-4B & \V{dose.q4.fefet_v2_read0003} & \V{dose.q4.fefet_v2_read000625} & \V{dose.q4.fefet_v2_read00125} & \V{dose.q4.fefet_v2_read0025} & \V{dose.q4.fefet_v2_read005} & \V{dose.q4.fefet_v2_read0075} & \V{dose.q4.fefet_v2} & \V{x50.q4} & \V{x90.q4} \\
Qwen3.5-9B & \V{dose.q9.fefet_v2_read0003} & \V{dose.q9.fefet_v2_read000625} & \V{dose.q9.fefet_v2_read00125} & \V{dose.q9.fefet_v2_read0025} & \V{dose.q9.fefet_v2_read005} & \V{dose.q9.fefet_v2_read0075} & \V{dose.q9.fefet_v2} & \V{x50.q9} & \V{x90.q9} \\
Qwen2.5-7B & \V{dose.q7.fefet_v2_read0003} & \V{dose.q7.fefet_v2_read000625} & \V{dose.q7.fefet_v2_read00125} & \V{dose.q7.fefet_v2_read0025} & \V{dose.q7.fefet_v2_read005} & \V{dose.q7.fefet_v2_read0075} & \V{dose.q7.fefet_v2} & \V{x50.q7} & \V{x90.q7} \\
Dream-7B & \V{dose.dr.fefet_v2_read0003} & \V{dose.dr.fefet_v2_read000625} & \V{dose.dr.fefet_v2_read00125} & \V{dose.dr.fefet_v2_read0025} & \V{dose.dr.fefet_v2_read005} & \V{dose.dr.fefet_v2_read0075} & \V{dose.dr.fefet_v2} & \V{x50.dr} & \V{x90.dr} \\
LLaDA-8B & \V{dose.ll.fefet_v2_read0003} & \V{dose.ll.fefet_v2_read000625} & \V{dose.ll.fefet_v2_read00125} & \V{dose.ll.fefet_v2_read0025} & \V{dose.ll.fefet_v2_read005} & \V{dose.ll.fefet_v2_read0075} & \V{dose.ll.fefet_v2} & \V{x50.ll} & \V{x90.ll} \\
\bottomrule\end{tabular}}
\newcommand{\TabKnees}{%
\begin{tabular}{@{}llllll@{}}\toprule
Model & Converter & Analog knee & Fake-quant knee & Difference & H2 \\\midrule
Qwen3.5-4B & DAC & \V{knee.q4.dac.analog} & \V{knee.q4.dac.fq} & \V{knee.q4.dac.diff} & \V{knee.q4.dac.h} \\
 & ADC & \V{knee.q4.adc.analog} & \V{knee.q4.adc.fq} & \V{knee.q4.adc.diff} & \V{knee.q4.adc.h} \\
Qwen3.5-9B & DAC & \V{knee.q9.dac.analog} & \V{knee.q9.dac.fq} & \V{knee.q9.dac.diff} & \V{knee.q9.dac.h} \\
 & ADC & \V{knee.q9.adc.analog} & \V{knee.q9.adc.fq} & \V{knee.q9.adc.diff} & \V{knee.q9.adc.h} \\
Qwen2.5-7B & DAC & \V{knee.q7.dac.analog} & \V{knee.q7.dac.fq} & \V{knee.q7.dac.diff} & \V{knee.q7.dac.h} \\
 & ADC & \V{knee.q7.adc.analog} & \V{knee.q7.adc.fq} & \V{knee.q7.adc.diff} & \V{knee.q7.adc.h} \\
Dream-7B & DAC & \V{knee.dr.dac.analog} & \V{knee.dr.dac.fq} & \V{knee.dr.dac.diff} & \V{knee.dr.dac.h} \\
 & ADC & \V{knee.dr.adc.analog} & \V{knee.dr.adc.fq} & \V{knee.dr.adc.diff} & \V{knee.dr.adc.h} \\
LLaDA-8B & DAC & \V{knee.ll.dac.analog} & \V{knee.ll.dac.fq} & \V{knee.ll.dac.diff} & \V{knee.ll.dac.h} \\
 & ADC & \V{knee.ll.adc.analog} & \V{knee.ll.adc.fq} & \V{knee.ll.adc.diff} & \V{knee.ll.adc.h} \\
\bottomrule\end{tabular}}

\newcommand{\TabLifetimeSourced}{%
\begin{tabular}{@{}llrllll@{}}\toprule
& & & \multicolumn{2}{c}{renormalised} & \multicolumn{2}{c}{not renormalised} \\\cmidrule(lr){4-5}\cmidrule(l){6-7}
Model & Preset & fresh & 1 month & 1 year & 1 month & 1 year \\\midrule
Qwen3.5-0.8B & FeFET, sourced & 0.09 & 0.09 $=$ & 0.10 $=$ & 0.08 $=$ & 0.08 $=$ \\
 & PCM, sourced & 0.01 & 0.01 fl. & 0.01 fl. & 0.00 fl. & 0.00 fl. \\
Qwen3.5-2B & FeFET, sourced & 0.56 & 0.58 $=$ & 0.57 $=$ & 0.57 $=$ & 0.56 $=$ \\
 & PCM, sourced & 0.01 & 0.00 fl. & 0.00 fl. & 0.00 fl. & 0.00 fl. \\
Qwen3.5-4B & FeFET, sourced & 0.93 & 0.93 $=$ & 0.94 $=$ & 0.93 $=$ & 0.92 $=$ \\
 & PCM, sourced & 0.61 & 0.00 $\neq$ & 0.00 $\neq$ & 0.00 $\neq$ & 0.00 $\neq$ \\
Qwen3.5-9B & FeFET, sourced & 0.97 & 0.97 $=$ & 0.97 $=$ & 0.98 $=$ & 0.98 $=$ \\
 & PCM, sourced & 0.86 & 0.00 $\neq$ & 0.00 $\neq$ & 0.00 $\neq$ & 0.00 $\neq$ \\
Qwen2.5-7B & FeFET, sourced & 0.95 & 0.94 $=$ & 0.95 $=$ & 0.95 $=$ & 0.96 $=$ \\
 & PCM, sourced & 0.93 & 0.55 $\neq$ & 0.25 $\neq$ & 0.00 $\neq$ & 0.00 $\neq$ \\
Dream-7B & FeFET, sourced & 0.96 & 0.95 $=$ & 0.94 $=$ & 0.96 $=$ & 0.94 $=$ \\
 & PCM, sourced & 0.79 & 0.00 $\neq$ & 0.00 $\neq$ & 0.00 $\neq$ & 0.00 $\neq$ \\
LLaDA-8B & FeFET, sourced & 0.94 & 0.94 $=$ & 0.94 $=$ & 0.94 $=$ & 0.94 $=$ \\
 & PCM, sourced & 0.90 & 0.75 ? & 0.66 $\neq$ & 0.00 $\neq$ & 0.00 $\neq$ \\
\bottomrule\end{tabular}}
\newcommand{\TabPlacement}{%
\begin{tabular}{@{}lllllll@{}}\toprule
Model & & all analog & linear attn. & full attn. & MLP & LM head \\\midrule
Qwen3.5-0.8B & retained & \V{h3a.q08.analog} & \V{h3a.q08.attn_linear} & \V{h3a.q08.attn_full} & \V{h3a.q08.mlp} & \V{h3a.q08.head} \\
 & parameter share (\%) & & \V{share.q08.attn_linear} & \V{share.q08.attn_full} & \V{share.q08.mlp} & \V{share.q08.head} \\
 & recovery per unit share & & \V{gpp.q08.attn_linear} & \V{gpp.q08.attn_full} & \V{gpp.q08.mlp} & \V{gpp.q08.head} \\
\addlinespace
Qwen3.5-2B & retained & \V{h3a.q2.analog} & \V{h3a.q2.attn_linear} & \V{h3a.q2.attn_full} & \V{h3a.q2.mlp} & \V{h3a.q2.head} \\
 & parameter share (\%) & & \V{share.q2.attn_linear} & \V{share.q2.attn_full} & \V{share.q2.mlp} & \V{share.q2.head} \\
 & recovery per unit share & & \V{gpp.q2.attn_linear} & \V{gpp.q2.attn_full} & \V{gpp.q2.mlp} & \V{gpp.q2.head} \\
\addlinespace
Qwen3.5-4B & retained & \V{h3a.q4.analog} & \V{h3a.q4.attn_linear} & \V{h3a.q4.attn_full} & \V{h3a.q4.mlp} & \V{h3a.q4.head} \\
 & parameter share (\%) & & \V{share.q4.attn_linear} & \V{share.q4.attn_full} & \V{share.q4.mlp} & \V{share.q4.head} \\
 & recovery per unit share & & \V{gpp.q4.attn_linear} & \V{gpp.q4.attn_full} & \V{gpp.q4.mlp} & \V{gpp.q4.head} \\
\addlinespace
Qwen3.5-9B & retained & \V{h3a.q9.analog} & \V{h3a.q9.attn_linear} & \V{h3a.q9.attn_full} & \V{h3a.q9.mlp} & \V{h3a.q9.head} \\
 & parameter share (\%) & & \V{share.q9.attn_linear} & \V{share.q9.attn_full} & \V{share.q9.mlp} & \V{share.q9.head} \\
 & recovery per unit share & & \V{gpp.q9.attn_linear} & \V{gpp.q9.attn_full} & \V{gpp.q9.mlp} & \V{gpp.q9.head} \\
\bottomrule\end{tabular}}
\newcommand{\TabSecondary}{%
\begin{tabular}{@{}llrrrrrrrrrr@{}}\toprule
& & \multicolumn{5}{c}{stress settings} & \multicolumn{5}{c}{sourced} \\\cmidrule(lr){3-7}\cmidrule(l){8-12}
Model & Task & SRAM & CMOS & FeFET & ReRAM & PCM & SRAM & CMOS & FeFET & ReRAM & PCM \\\midrule
Qwen3.5-0.8B & GSM8K & \V{ret.q08.sram} & \V{ret.q08.cmos} & \V{ret.q08.fefet_v2} & \V{ret.q08.reram_v2} & \V{ret.q08.pcm_v2} & \V{ret.q08.sram_src} & \V{ret.q08.cmos_src} & \V{ret.q08.fefet_v2_src} & \V{ret.q08.reram_v2_src} & \V{ret.q08.pcm_v2_src} \\
 & IFEval & \V{sec.ifeval.q08.sram} & \V{sec.ifeval.q08.cmos} & \V{sec.ifeval.q08.fefet_v2} & \V{sec.ifeval.q08.reram_v2} & \V{sec.ifeval.q08.pcm_v2} & \V{sec.ifeval.q08.sram_src} & \V{sec.ifeval.q08.cmos_src} & \V{sec.ifeval.q08.fefet_v2_src} & \V{sec.ifeval.q08.reram_v2_src} & \V{sec.ifeval.q08.pcm_v2_src} \\
 & ARC-C & \V{sec.arc.q08.sram} & \V{sec.arc.q08.cmos} & \V{sec.arc.q08.fefet_v2} & \V{sec.arc.q08.reram_v2} & \V{sec.arc.q08.pcm_v2} & \V{sec.arc.q08.sram_src} & \V{sec.arc.q08.cmos_src} & \V{sec.arc.q08.fefet_v2_src} & \V{sec.arc.q08.reram_v2_src} & \V{sec.arc.q08.pcm_v2_src} \\
\addlinespace
Qwen3.5-2B & GSM8K & \V{ret.q2.sram} & \V{ret.q2.cmos} & \V{ret.q2.fefet_v2} & \V{ret.q2.reram_v2} & \V{ret.q2.pcm_v2} & \V{ret.q2.sram_src} & \V{ret.q2.cmos_src} & \V{ret.q2.fefet_v2_src} & \V{ret.q2.reram_v2_src} & \V{ret.q2.pcm_v2_src} \\
 & IFEval & \V{sec.ifeval.q2.sram} & \V{sec.ifeval.q2.cmos} & \V{sec.ifeval.q2.fefet_v2} & \V{sec.ifeval.q2.reram_v2} & \V{sec.ifeval.q2.pcm_v2} & \V{sec.ifeval.q2.sram_src} & \V{sec.ifeval.q2.cmos_src} & \V{sec.ifeval.q2.fefet_v2_src} & \V{sec.ifeval.q2.reram_v2_src} & \V{sec.ifeval.q2.pcm_v2_src} \\
 & ARC-C & \V{sec.arc.q2.sram} & \V{sec.arc.q2.cmos} & \V{sec.arc.q2.fefet_v2} & \V{sec.arc.q2.reram_v2} & \V{sec.arc.q2.pcm_v2} & \V{sec.arc.q2.sram_src} & \V{sec.arc.q2.cmos_src} & \V{sec.arc.q2.fefet_v2_src} & \V{sec.arc.q2.reram_v2_src} & \V{sec.arc.q2.pcm_v2_src} \\
\addlinespace
Qwen3.5-4B & GSM8K & \V{ret.q4.sram} & \V{ret.q4.cmos} & \V{ret.q4.fefet_v2} & \V{ret.q4.reram_v2} & \V{ret.q4.pcm_v2} & \V{ret.q4.sram_src} & \V{ret.q4.cmos_src} & \V{ret.q4.fefet_v2_src} & \V{ret.q4.reram_v2_src} & \V{ret.q4.pcm_v2_src} \\
 & IFEval & \V{sec.ifeval.q4.sram} & \V{sec.ifeval.q4.cmos} & \V{sec.ifeval.q4.fefet_v2} & \V{sec.ifeval.q4.reram_v2} & \V{sec.ifeval.q4.pcm_v2} & \V{sec.ifeval.q4.sram_src} & \V{sec.ifeval.q4.cmos_src} & \V{sec.ifeval.q4.fefet_v2_src} & \V{sec.ifeval.q4.reram_v2_src} & \V{sec.ifeval.q4.pcm_v2_src} \\
 & ARC-C & \V{sec.arc.q4.sram} & \V{sec.arc.q4.cmos} & \V{sec.arc.q4.fefet_v2} & \V{sec.arc.q4.reram_v2} & \V{sec.arc.q4.pcm_v2} & \V{sec.arc.q4.sram_src} & \V{sec.arc.q4.cmos_src} & \V{sec.arc.q4.fefet_v2_src} & \V{sec.arc.q4.reram_v2_src} & \V{sec.arc.q4.pcm_v2_src} \\
\addlinespace
Qwen3.5-9B & GSM8K & \V{ret.q9.sram} & \V{ret.q9.cmos} & \V{ret.q9.fefet_v2} & \V{ret.q9.reram_v2} & \V{ret.q9.pcm_v2} & \V{ret.q9.sram_src} & \V{ret.q9.cmos_src} & \V{ret.q9.fefet_v2_src} & \V{ret.q9.reram_v2_src} & \V{ret.q9.pcm_v2_src} \\
 & IFEval & \V{sec.ifeval.q9.sram} & \V{sec.ifeval.q9.cmos} & \V{sec.ifeval.q9.fefet_v2} & \V{sec.ifeval.q9.reram_v2} & \V{sec.ifeval.q9.pcm_v2} & \V{sec.ifeval.q9.sram_src} & \V{sec.ifeval.q9.cmos_src} & \V{sec.ifeval.q9.fefet_v2_src} & \V{sec.ifeval.q9.reram_v2_src} & \V{sec.ifeval.q9.pcm_v2_src} \\
 & ARC-C & \V{sec.arc.q9.sram} & \V{sec.arc.q9.cmos} & \V{sec.arc.q9.fefet_v2} & \V{sec.arc.q9.reram_v2} & \V{sec.arc.q9.pcm_v2} & \V{sec.arc.q9.sram_src} & \V{sec.arc.q9.cmos_src} & \V{sec.arc.q9.fefet_v2_src} & \V{sec.arc.q9.reram_v2_src} & \V{sec.arc.q9.pcm_v2_src} \\
\addlinespace
Qwen2.5-7B & GSM8K & \V{ret.q7.sram} & \V{ret.q7.cmos} & \V{ret.q7.fefet_v2} & \V{ret.q7.reram_v2} & \V{ret.q7.pcm_v2} & \V{ret.q7.sram_src} & \V{ret.q7.cmos_src} & \V{ret.q7.fefet_v2_src} & \V{ret.q7.reram_v2_src} & \V{ret.q7.pcm_v2_src} \\
 & IFEval & \V{sec.ifeval.q7.sram} & \V{sec.ifeval.q7.cmos} & \V{sec.ifeval.q7.fefet_v2} & \V{sec.ifeval.q7.reram_v2} & \V{sec.ifeval.q7.pcm_v2} & \V{sec.ifeval.q7.sram_src} & \V{sec.ifeval.q7.cmos_src} & \V{sec.ifeval.q7.fefet_v2_src} & \V{sec.ifeval.q7.reram_v2_src} & \V{sec.ifeval.q7.pcm_v2_src} \\
 & ARC-C & \V{sec.arc.q7.sram} & \V{sec.arc.q7.cmos} & \V{sec.arc.q7.fefet_v2} & \V{sec.arc.q7.reram_v2} & \V{sec.arc.q7.pcm_v2} & \V{sec.arc.q7.sram_src} & \V{sec.arc.q7.cmos_src} & \V{sec.arc.q7.fefet_v2_src} & \V{sec.arc.q7.reram_v2_src} & \V{sec.arc.q7.pcm_v2_src} \\
\bottomrule\end{tabular}}

\newcommand{\HSixgpulo}{1.03}
\newcommand{\HSixgpuhi}{45.2}
\newcommand{\HSixnitems}{128}

\expandafter\def\csname v4@en.c.fomw.low\endcsname{6.9}
\expandafter\def\csname v4@en.c.edac.low\endcsname{1.27}
\expandafter\def\csname v4@en.c.emac.low\endcsname{4.2}
\expandafter\def\csname v4@en.c.edig.low\endcsname{0.32}
\expandafter\def\csname v4@en.c.emem.low\endcsname{0.219}
\expandafter\def\csname v4@en.c.fomw.mid\endcsname{13.9}
\expandafter\def\csname v4@en.c.edac.mid\endcsname{1.27}
\expandafter\def\csname v4@en.c.emac.mid\endcsname{16.6}
\expandafter\def\csname v4@en.c.edig.mid\endcsname{0.59}
\expandafter\def\csname v4@en.c.emem.mid\endcsname{3.97}
\expandafter\def\csname v4@en.c.fomw.high\endcsname{191}
\expandafter\def\csname v4@en.c.edac.high\endcsname{6.33}
\expandafter\def\csname v4@en.c.emac.high\endcsname{100}
\expandafter\def\csname v4@en.c.edig.high\endcsname{1.5}
\expandafter\def\csname v4@en.c.emem.high\endcsname{20.3}
\expandafter\def\csname v4@en.lit.share.lo\endcsname{35}
\expandafter\def\csname v4@en.lit.share.hi\endcsname{62}
\expandafter\def\csname v4@en.lit.chips.lo\endcsname{1{,}700}
\expandafter\def\csname v4@en.lit.chips.hi\endcsname{1{,}900}
\expandafter\def\csname v4@en.kv.bytes\endcsname{57{,}344}
\expandafter\def\csname v4@en.gpu.name\endcsname{A100 PCIe 40GB}
\expandafter\def\csname v4@en.gpu.bs.lo\endcsname{4}
\expandafter\def\csname v4@en.gpu.bs.hi\endcsname{16}
\expandafter\def\csname v4@en.gpu.idlew.lo\endcsname{38}
\expandafter\def\csname v4@en.gpu.idlew.hi\endcsname{49}
\expandafter\def\csname v4@en.gpu.idleshare.lo\endcsname{19}
\expandafter\def\csname v4@en.gpu.idleshare.hi\endcsname{36}
\expandafter\def\csname v4@en.nprobed\endcsname{5}
\expandafter\def\csname v4@en.v.r.mid.lo\endcsname{102}
\expandafter\def\csname v4@en.v.r.mid.hi\endcsname{386}
\expandafter\def\csname v4@en.v.r.high.lo\endcsname{20}
\expandafter\def\csname v4@en.v.r.high.hi\endcsname{73}
\expandafter\def\csname v4@en.v.nmodels\endcsname{4}
\expandafter\def\csname v4@en.v.nsupported\endcsname{4}
\expandafter\def\csname v4@en.r.mid.ai.lo\endcsname{82}
\expandafter\def\csname v4@en.r.mid.ai.hi\endcsname{246}
\expandafter\def\csname v4@en.r.mid.anchor.lo\endcsname{41}
\expandafter\def\csname v4@en.r.mid.anchor.hi\endcsname{318}
\expandafter\def\csname v4@en.r.high.ai.lo\endcsname{16}
\expandafter\def\csname v4@en.r.high.ai.hi\endcsname{47}
\expandafter\def\csname v4@en.r.high.anchor.lo\endcsname{4.0}
\expandafter\def\csname v4@en.r.high.anchor.hi\endcsname{47}
\expandafter\def\csname v4@en.v.mem.lo\endcsname{90}
\expandafter\def\csname v4@en.v.mem.hi\endcsname{95}
\expandafter\def\csname v4@en.v.conv.lo\endcsname{0.4}
\expandafter\def\csname v4@en.v.conv.hi\endcsname{5}
\expandafter\def\csname v4@en.v.dacmax\endcsname{0.1}
\expandafter\def\csname v4@en.dream.dig.mid\endcsname{29}
\expandafter\def\csname v4@en.dream.mem.mid\endcsname{20}
\expandafter\def\csname v4@en.dream.mac.mid\endcsname{46}
\expandafter\def\csname v4@en.x.sys.mid.lo\endcsname{36}
\expandafter\def\csname v4@en.x.sys.mid.hi\endcsname{135}
\expandafter\def\csname v4@en.x.sys.high.lo\endcsname{6.9}
\expandafter\def\csname v4@en.x.sys.high.hi\endcsname{26}
\expandafter\def\csname v4@en.s.fomw.low.lo\endcsname{105}
\expandafter\def\csname v4@en.s.fomw.low.hi\endcsname{389}
\expandafter\def\csname v4@en.s.fomw.high.lo\endcsname{63}
\expandafter\def\csname v4@en.s.fomw.high.hi\endcsname{327}
\expandafter\def\csname v4@en.s.emac.low.lo\endcsname{145}
\expandafter\def\csname v4@en.s.emac.low.hi\endcsname{407}
\expandafter\def\csname v4@en.s.emac.high.lo\endcsname{31}
\expandafter\def\csname v4@en.s.emac.high.hi\endcsname{288}
\expandafter\def\csname v4@en.s.edig.low.lo\endcsname{118}
\expandafter\def\csname v4@en.s.edig.low.hi\endcsname{389}
\expandafter\def\csname v4@en.s.edig.high.lo\endcsname{70}
\expandafter\def\csname v4@en.s.edig.high.hi\endcsname{378}
\expandafter\def\csname v4@en.s.emem.low.lo\endcsname{126}
\expandafter\def\csname v4@en.s.emem.low.hi\endcsname{2653}
\expandafter\def\csname v4@en.s.emem.high.lo\endcsname{29}
\expandafter\def\csname v4@en.s.emem.high.hi\endcsname{82}
\expandafter\def\csname v4@en.s.other.min\endcsname{31}
\expandafter\def\csname v4@en.r.stress.tot.lo\endcsname{11}
\expandafter\def\csname v4@en.r.stress.tot.hi\endcsname{132}
\expandafter\def\csname v4@en.r.stress.high.lo\endcsname{2.3}
\expandafter\def\csname v4@en.r.stress.high.hi\endcsname{21}
\expandafter\def\csname v4@en.x.io.sram.ar\endcsname{2.2}
\expandafter\def\csname v4@en.x.io.sram.dream\endcsname{13}
\expandafter\def\csname v4@en.x.io.mid.lo\endcsname{31}
\expandafter\def\csname v4@en.x.io.mid.hi\endcsname{276}
\expandafter\def\csname v4@en.x.io.high.lo\endcsname{6.1}
\expandafter\def\csname v4@en.x.io.high.hi\endcsname{53}
\expandafter\def\csname v4@cliff.q2.eosr\endcsname{0.17}
\expandafter\def\csname v4@cliff.q4.eosr\endcsname{0.54}
\expandafter\def\csname v4@cliff.q7.acc\endcsname{0.47}
\expandafter\def\csname v4@cliff.q7.eosr\endcsname{0.91}
\expandafter\def\csname v4@cliff.q9.acc\endcsname{0.00}
\expandafter\def\csname v4@cliff.q9.eosr\endcsname{0.92}
\expandafter\def\csname v4@cliff.silent.names\endcsname{Qwen3.5-9B and Qwen2.5-7B}
\expandafter\def\csname v4@count.pred.all.agree\endcsname{58}
\expandafter\def\csname v4@count.pred.lin.agree\endcsname{58}
\expandafter\def\csname v4@count.pred.lin.total\endcsname{63}
\expandafter\def\csname v4@count.pred.miss\endcsname{5}
\expandafter\def\csname v4@count.pred.miss.under\endcsname{5}
\expandafter\def\csname v4@count.pred.near.agree\endcsname{58}
\expandafter\def\csname v4@count.pred.near.total\endcsname{63}
\expandafter\def\csname v4@count.pred.pcmfresh.agree\endcsname{2}
\expandafter\def\csname v4@count.pred.pcmfresh.total\endcsname{7}
\expandafter\def\csname v4@count.pred.src.agree\endcsname{33}
\expandafter\def\csname v4@count.pred.src.total\endcsname{35}
\expandafter\def\csname v4@count.pred.stress.agree\endcsname{25}
\expandafter\def\csname v4@count.pred.stress.total\endcsname{28}
\expandafter\def\csname v4@count.predlife.agree\endcsname{20}
\expandafter\def\csname v4@count.predlife.total\endcsname{21}
\expandafter\def\csname v4@dose.fold\endcsname{33}
\expandafter\def\csname v4@fefet.retloss.mo\endcsname{2.2}
\expandafter\def\csname v4@pcm.growth.mo\endcsname{1.65}
\expandafter\def\csname v4@pcm.growth.yr\endcsname{1.82}
\expandafter\def\csname v4@pcm.src.sigma.mo\endcsname{4.1}
\expandafter\def\csname v4@pcm.x50above.names\endcsname{Qwen2.5-7B and LLaDA-8B}
\expandafter\def\csname v4@pred.maxmiss\endcsname{0.16}
\expandafter\def\csname v4@pred.medabserr\endcsname{0.01}
\expandafter\def\csname v4@pred.misslist\endcsname{Qwen3.5-2B FeFET sourced 0.41 predicted, 0.56 observed; Qwen3.5-4B SRAM stress 0.76 predicted, 0.92 observed; Qwen3.5-4B FeFET sourced 0.82 predicted, 0.93 observed; Qwen2.5-7B CMOS stress 0.47 predicted, 0.54 observed; Dream-7B SRAM stress 0.88 predicted, 0.99 observed}
\expandafter\def\csname v4@req.adc.hi\endcsname{8}
\expandafter\def\csname v4@req.adc.lo\endcsname{5}
\expandafter\def\csname v4@req.dac.hi\endcsname{8}
\expandafter\def\csname v4@req.dac.lo\endcsname{7}
\expandafter\def\csname v4@stress.ratio.hi\endcsname{14}
\expandafter\def\csname v4@stress.ratio.lo\endcsname{6}
\expandafter\def\csname v4@x50pt.dr\endcsname{2.84}
\expandafter\def\csname v4@x50pt.ll\endcsname{6.13}
\expandafter\def\csname v4@x50pt.q2\endcsname{1.50}
\expandafter\def\csname v4@x50pt.q4\endcsname{2.67}
\expandafter\def\csname v4@x50pt.q7\endcsname{4.98}
\expandafter\def\csname v4@x50pt.q9\endcsname{2.84}
\newcommand{\TabPredict}{%
\begin{tabular}{@{}lcccccccccc@{}}\toprule
& \multicolumn{5}{c}{Stress settings} & \multicolumn{5}{c}{Sourced presets} \\\cmidrule(lr){2-6}\cmidrule(l){7-11}
Model & SRAM & CMOS & FeFET & ReRAM & PCM & SRAM & CMOS & FeFET & ReRAM & PCM \\
$\sigread$ at 1 month ($10^{-3}$) & 2 & 5 & 10 & 15 & 33 & 0.33 & 0.55 & 1.7 & 1 & 4.1 \\\midrule
Qwen3.5-0.8B & 0.07/0.06 & 0.01/0.02 & \textcolor{black!45}{0.00/0.00} & 0.00/0.00 & 0.00/0.00 & 0.22/0.37 & 0.28/0.38 & 0.12/0.09 & 0.24/0.23 & 0.01/0.01 \\
Qwen3.5-2B & 0.26/0.48 & 0.00/0.00 & \textcolor{black!45}{0.00/0.00} & 0.00/0.00 & 0.00/0.00 & 0.84/0.86 & 0.84/0.87 & \textbf{0.41/0.56} & 0.79/0.76 & 0.01/0.00 \\
Qwen3.5-4B & \textbf{0.76/0.92} & 0.00/0.01 & \textcolor{black!45}{0.00/0.00} & 0.00/0.00 & 0.00/0.00 & 0.97/0.98 & 0.97/0.98 & \textbf{0.82/0.93} & 0.97/0.96 & 0.19/0.00 \\
Qwen3.5-9B & 0.93/0.98 & 0.00/0.00 & \textcolor{black!45}{0.00/0.00} & 0.00/0.00 & 0.00/0.00 & 0.99/1.00 & 0.99/1.00 & 0.94/0.98 & 0.99/0.98 & 0.25/0.00 \\
Qwen2.5-7B & 0.94/0.95 & \textbf{0.47/0.54} & \textcolor{black!45}{0.00/0.00} & 0.00/0.00 & 0.00/0.00 & 0.95/0.97 & 0.97/0.97 & 0.95/0.95 & 0.96/0.96 & 0.60/0.55 \\
Dream-7B & \textbf{0.88/0.99} & 0.00/0.00 & \textcolor{black!45}{0.00/0.00} & 0.00/0.00 & 0.00/0.00 & 1.01/1.03 & 1.00/1.03 & 0.91/0.95 & 0.98/0.92 & 0.23/0.00 \\
LLaDA-8B & 0.93/0.96 & 0.75/0.77 & \textcolor{black!45}{0.01/0.01} & 0.01/0.00 & 0.01/0.00 & 0.94/0.98 & 0.96/0.98 & 0.93/0.95 & 0.94/0.95 & 0.80/0.75 \\
\bottomrule\end{tabular}}
\newcommand{\TabSummary}{%
\begin{tabular}{@{}lrrrrrccr@{}}\toprule
& & & \multicolumn{3}{c}{Read-noise threshold} & & & \\\cmidrule(lr){4-6}
Model & Clean & $\Rp$ & $x_{50}$ & SNR at & $x_{90}$ & Survives, & Converters & GPU/analog \\
 & acc. & ($10^{-3}$) & ($10^{-3}$) & $x_{50}$ & ($10^{-3}$) & sourced & DAC/ADC & energy \\\midrule
Qwen3.5-0.8B & 0.54 & 16.8 & -- & -- & -- & 0/4 & -- & -- \\
Qwen3.5-2B & 0.81 & 12.5 & 1.50 & 8.3 & -- & 0/4 & -- & -- \\
Qwen3.5-4B & 0.92 & 10.9 & 2.67 & 4.1 & 2.09 & 4/4 & 8/8 & 200 \\
Qwen3.5-9B & 0.95 & 12.3 & 2.84 & 4.3 & 2.50 & 4/4 & 8/6 & 422 \\
Qwen2.5-7B & 0.91 & 16.4 & 4.98 & 3.3 & 4.50 & 4/4 & 7/5 & 149 \\
Dream-7B & 0.81 & 14.5 & 2.84 & 5.1 & 2.38 & 3/4 & 7/5 & 202 \\
LLaDA-8B & 0.73 & 17.8 & 6.13 & 2.9 & 3.86 & 4/4 & -- & -- \\
\bottomrule\end{tabular}}

\expandafter\def\csname v4@aud.bh.h1.bh\endcsname{115}
\expandafter\def\csname v4@aud.bh.h1.raw\endcsname{115}
\expandafter\def\csname v4@aud.bh.h1.tests\endcsname{140}
\expandafter\def\csname v4@aud.bh.h3a.bh\endcsname{15}
\expandafter\def\csname v4@aud.bh.h3a.raw\endcsname{16}
\expandafter\def\csname v4@aud.bh.h3a.tests\endcsname{23}
\expandafter\def\csname v4@aud.bh.h3b.bh\endcsname{12}
\expandafter\def\csname v4@aud.bh.h3b.raw\endcsname{13}
\expandafter\def\csname v4@aud.bh.h3b.tests\endcsname{27}
\expandafter\def\csname v4@aud.churn.big.gained.hi\endcsname{40}
\expandafter\def\csname v4@aud.churn.big.gained.lo\endcsname{28}
\expandafter\def\csname v4@aud.churn.big.lost.hi\endcsname{10}
\expandafter\def\csname v4@aud.churn.big.lost.lo\endcsname{2}
\expandafter\def\csname v4@aud.churn.big.twingained.hi\endcsname{33}
\expandafter\def\csname v4@aud.churn.big.twingained.lo\endcsname{27}
\expandafter\def\csname v4@aud.churn.big.twinlost.hi\endcsname{5}
\expandafter\def\csname v4@aud.churn.big.twinlost.lo\endcsname{3}
\expandafter\def\csname v4@aud.frag.ar.rho.hi\endcsname{0.53}
\expandafter\def\csname v4@aud.frag.ar.rho.lo\endcsname{0.36}
\expandafter\def\csname v4@aud.frag.q7.allk\endcsname{21}
\expandafter\def\csname v4@aud.frag.q7.expallk\endcsname{4}
\expandafter\def\csname v4@aud.frag.q7.q1\endcsname{32}
\expandafter\def\csname v4@aud.frag.q7.q4\endcsname{78}
\expandafter\def\csname v4@aud.gib.cliffgib.max\endcsname{13}
\expandafter\def\csname v4@aud.gib.map.caught\endcsname{15}
\expandafter\def\csname v4@aud.gib.map.fail\endcsname{29}
\expandafter\def\csname v4@aud.gib.map.missed\endcsname{14}
\expandafter\def\csname v4@aud.gib.map.missed.budget\endcsname{3}
\expandafter\def\csname v4@aud.gib.map.missed.loop\endcsname{3}
\expandafter\def\csname v4@aud.gib.map.missed.wrong\endcsname{8}
\expandafter\def\csname v4@aud.gib.q2.cliffbudget\endcsname{65}
\expandafter\def\csname v4@aud.gib.q2.cliffloop\endcsname{21}
\expandafter\def\csname v4@aud.gib.q9.cliffgib\endcsname{0}
\expandafter\def\csname v4@aud.gib.q9.cliffwrong\endcsname{91}
\expandafter\def\csname v4@aud.gib.ratio.hi\endcsname{4.3}
\expandafter\def\csname v4@aud.gib.ratio.lo\endcsname{1.3}
\expandafter\def\csname v4@aud.gib.sigma50.hi\endcsname{7.6}
\expandafter\def\csname v4@aud.gib.sigma50.lo\endcsname{6.0}
\expandafter\def\csname v4@aud.h3aii.cmos\endcsname{+0.57 (+0.50 to +0.64)}
\expandafter\def\csname v4@aud.h3aii.pcmsrc\endcsname{+0.58 (+0.50 to +0.65)}
\expandafter\def\csname v4@aud.sec.n\endcsname{50}
\expandafter\def\csname v4@aud.sec.rho.arcgsm\endcsname{0.88}
\newcommand{\TabHThreeaii}{%
\begin{tabular}{@{}lccc@{}}\toprule
Preset & Qwen2.5-7B & Qwen3.5-9B & Difference (95\,\% CI) \\\midrule
SRAM, stress & 0.95 & 0.98 & \(-\)0.02 (\(-\)0.04 to +0.00) \\
SRAM, sourced & 0.97 & 1.00 & \(-\)0.02 (\(-\)0.04 to \(-\)0.00) \\
CMOS, stress & 0.57 & 0.00 & +0.57 (+0.50 to +0.64) \\
CMOS, sourced & 0.97 & 1.00 & \(-\)0.03 (\(-\)0.05 to \(-\)0.00) \\
FeFET, stress & 0.00 & 0.00 & both at the floor \\
FeFET, sourced & 0.95 & 0.98 & \(-\)0.03 (\(-\)0.06 to \(-\)0.01) \\
ReRAM, stress & 0.00 & 0.00 & both at the floor \\
ReRAM, sourced & 0.96 & 0.98 & \(-\)0.02 (\(-\)0.05 to +0.01) \\
PCM, stress & 0.00 & 0.00 & both at the floor \\
PCM, sourced & 0.58 & 0.00 & +0.58 (+0.50 to +0.65) \\
\bottomrule\end{tabular}}
\newcommand{\TabChurn}{%
\begin{tabular}{@{}lrrrrrrrrrr@{}}\toprule
& \multicolumn{2}{c}{SRAM} & \multicolumn{2}{c}{CMOS} & \multicolumn{2}{c}{FeFET} & \multicolumn{2}{c}{ReRAM} & \multicolumn{2}{c}{8-bit twin} \\
\cmidrule(lr){2-3}\cmidrule(lr){4-5}\cmidrule(lr){6-7}\cmidrule(lr){8-9}\cmidrule(l){10-11}
Model & lost & gained & lost & gained & lost & gained & lost & gained & lost & gained \\\midrule
Qwen3.5-0.8B & 70 & 8 & 69 & 8 & 92 & 2 & 81 & 4 & 78 & 6 \\
Qwen3.5-2B & 22 & 33 & 21 & 34 & 48 & 17 & 30 & 25 & 25 & 27 \\
Qwen3.5-4B & 5 & 37 & 5 & 34 & 10 & 33 & 6 & 30 & 5 & 31 \\
Qwen3.5-9B & 2 & 28 & 2 & 33 & 4 & 40 & 4 & 37 & 3 & 33 \\
Qwen2.5-7B & 6 & 33 & 6 & 31 & 8 & 29 & 8 & 34 & 5 & 27 \\
\bottomrule\end{tabular}}
\newcommand{\TabFragile}{%
\begin{tabular}{@{}lccccccc@{}}\toprule
Model & $\sigread$ ($10^{-3}$) & $R$ & lost, shortest & lost, longest & $\rho$ & dispersion & lost on every chip \\
& & & quartile (\%) & quartile (\%) & & index & obs.\ / indep.\ (\%) \\\midrule
Qwen3.5-0.8B & 0.625 & 0.30 & 55 & 92 & 0.44 & 1.5 & 52 / 42 \\
Qwen3.5-2B & 1.25 & 0.77 & 14 & 48 & 0.38 & 1.6 & 9 / 2 \\
Qwen3.5-4B & 2.5 & 0.66 & 18 & 59 & 0.50 & 2.2 & 9 / 1 \\
Qwen3.5-9B & 2.5 & 0.90 & 3 & 24 & 0.36 & 2.1 & 1 / 0 \\
Qwen2.5-7B & 5 & 0.47 & 32 & 78 & 0.53 & 2.3 & 21 / 4 \\
LLaDA-8B & 5 & 0.75 & -- & -- & -- & 1.6 & 4 / 1 \\
\bottomrule\end{tabular}}
\newcommand{\TabGibberish}{%
\begin{tabular}{@{}lrrrrrrrrrr@{}}\toprule
& \multicolumn{5}{c}{Stress settings} & \multicolumn{5}{c}{Sourced presets} \\\cmidrule(lr){2-6}\cmidrule(l){7-11}
Model & SRAM & CMOS & FeFET & ReRAM & PCM & SRAM & CMOS & FeFET & ReRAM & PCM \\\midrule
Qwen3.5-0.8B & 0 & 2 & 98 & 99 & 99 & 0 & 0 & 0 & 0 & 0 \\
Qwen3.5-2B & 0 & 2 & 99 & 100 & 100 & 0 & 0 & 0 & 0 & 0 \\
Qwen3.5-4B & 0 & 10 & 100 & 100 & 100 & 0 & 0 & 0 & 0 & 0 \\
Qwen3.5-9B & 0 & 0 & 100 & 100 & 100 & 0 & 0 & 0 & 0 & 0 \\
Qwen2.5-7B & 0 & 0 & 98 & 100 & 100 & 0 & 0 & 0 & 0 & 0 \\
\bottomrule\end{tabular}}

\expandafter\def\csname v4@ra.len.a.raw\endcsname{1.7}
\expandafter\def\csname v4@ra.len.a.raw.hi\endcsname{3.9}
\expandafter\def\csname v4@ra.len.a.raw.lo\endcsname{$-$0.4}
\expandafter\def\csname v4@ra.len.a.std\endcsname{$-$6.3}
\expandafter\def\csname v4@ra.len.a.std.hi\endcsname{$-$3.6}
\expandafter\def\csname v4@ra.len.a.std.lo\endcsname{$-$9.1}
\expandafter\def\csname v4@ra.len.b.n9\endcsname{155}
\expandafter\def\csname v4@ra.len.b.raw\endcsname{46.4}
\expandafter\def\csname v4@ra.len.b.shrink\endcsname{6}
\expandafter\def\csname v4@ra.len.b.std\endcsname{43.4}
\expandafter\def\csname v4@ra.len.b.std.hi\endcsname{45.5}
\expandafter\def\csname v4@ra.len.b.std.lo\endcsname{41.3}
\expandafter\def\csname v4@ra.len.q7\endcsname{231}
\expandafter\def\csname v4@ra.len.q9\endcsname{342}
\expandafter\def\csname v4@ra.margin.max\endcsname{13.6}
\expandafter\def\csname v4@ra.margin.min\endcsname{1.20}
\expandafter\def\csname v4@ra.margin.min.hi\endcsname{1.34}
\expandafter\def\csname v4@ra.margin.min.lo\endcsname{1.14}
\expandafter\def\csname v4@ra.mon.base\endcsname{0.105}
\expandafter\def\csname v4@ra.mon.cells\endcsname{25}
\expandafter\def\csname v4@ra.mon.items\endcsname{20{,}475}
\expandafter\def\csname v4@ra.mon.n\endcsname{80}
\expandafter\def\csname v4@ra.mon.npv\endcsname{0.034}
\expandafter\def\csname v4@ra.mon.ppv\endcsname{0.63}
\expandafter\def\csname v4@ra.mon.ppv.hi\endcsname{0.66}
\expandafter\def\csname v4@ra.mon.ppv.lo\endcsname{0.60}
\expandafter\def\csname v4@ra.mon.rho\endcsname{0.98}
\expandafter\def\csname v4@ra.mon.rho.hi\endcsname{0.99}
\expandafter\def\csname v4@ra.mon.rho.lo\endcsname{0.97}
\expandafter\def\csname v4@ra.mon.sens\endcsname{72}
\expandafter\def\csname v4@ra.mon.sens.hi\endcsname{75}
\expandafter\def\csname v4@ra.mon.sens.lo\endcsname{67}
\expandafter\def\csname v4@ra.mon.spec\endcsname{95}
\expandafter\def\csname v4@ra.mon.spec.hi\endcsname{96}
\expandafter\def\csname v4@ra.mon.spec.lo\endcsname{94}
\expandafter\def\csname v4@ra.pred.all.n\endcsname{63}
\expandafter\def\csname v4@ra.pred.all.snr\endcsname{47}
\expandafter\def\csname v4@ra.pred.nf.diff\endcsname{8}
\expandafter\def\csname v4@ra.pred.nf.diff.hi\endcsname{15}
\expandafter\def\csname v4@ra.pred.nf.diff.lo\endcsname{1}
\expandafter\def\csname v4@ra.pred.nf.diffin\endcsname{6}
\expandafter\def\csname v4@ra.pred.nf.diffin.hi\endcsname{13}
\expandafter\def\csname v4@ra.pred.nf.diffin.lo\endcsname{$-$1}
\expandafter\def\csname v4@ra.pred.nf.dose\endcsname{37}
\expandafter\def\csname v4@ra.pred.nf.n\endcsname{42}
\expandafter\def\csname v4@ra.pred.nf.snr\endcsname{29}
\expandafter\def\csname v4@ra.pred.nf.snrin\endcsname{31}
\expandafter\def\csname v4@ra.pred.nfloor\endcsname{21}
\expandafter\def\csname v4@ra.rr.dis.chip\endcsname{18.2}
\expandafter\def\csname v4@ra.rr.dis.d\endcsname{0.26}
\expandafter\def\csname v4@ra.rr.dis.d.hi\endcsname{0.87}
\expandafter\def\csname v4@ra.rr.dis.d.lo\endcsname{$-$0.32}
\expandafter\def\csname v4@ra.rr.dis.read\endcsname{18.0}
\expandafter\def\csname v4@ra.rr.p\endcsname{0.15}
\expandafter\def\csname v4@ra.rr.pow.p\endcsname{74}
\expandafter\def\csname v4@ra.rr.pow.p2\endcsname{27}
\expandafter\def\csname v4@ra.rr.pow.sd\endcsname{0.015}
\expandafter\def\csname v4@ra.rr.pow.sd2\endcsname{0.010}
\expandafter\def\csname v4@ra.rr.sdchip\endcsname{0.011}
\expandafter\def\csname v4@ra.rr.sdchip.hi\endcsname{0.015}
\expandafter\def\csname v4@ra.rr.sdchip.lo\endcsname{0.008}
\expandafter\def\csname v4@ra.rr.sdread\endcsname{0.010}
\expandafter\def\csname v4@ra.rr.sdread.hi\endcsname{0.012}
\expandafter\def\csname v4@ra.rr.sdread.lo\endcsname{0.006}
\expandafter\def\csname v4@ra.sil.q2\endcsname{0.63}
\expandafter\def\csname v4@ra.sil.q2.hi\endcsname{0.69}
\expandafter\def\csname v4@ra.sil.q2.lo\endcsname{0.58}
\expandafter\def\csname v4@ra.sil.q4\endcsname{0.62}
\expandafter\def\csname v4@ra.sil.q4.hi\endcsname{0.69}
\expandafter\def\csname v4@ra.sil.q4.lo\endcsname{0.54}
\expandafter\def\csname v4@ra.sil.q7\endcsname{0.91}
\expandafter\def\csname v4@ra.sil.q7.hi\endcsname{0.93}
\expandafter\def\csname v4@ra.sil.q7.lo\endcsname{0.89}
\expandafter\def\csname v4@ra.sil.q9\endcsname{0.89}
\expandafter\def\csname v4@ra.sil.q9.hi\endcsname{0.92}
\expandafter\def\csname v4@ra.sil.q9.lo\endcsname{0.85}
\expandafter\def\csname v4@ra.tgt.big.min125\endcsname{0.93}
\expandafter\def\csname v4@ra.tgt.fefet.c\endcsname{1.74}
\expandafter\def\csname v4@ra.tgt.fefet.fint\endcsname{42}
\expandafter\def\csname v4@ra.tgt.fefet.fknee\endcsname{58}
\expandafter\def\csname v4@ra.tgt.fefet.hi\endcsname{5.50}
\expandafter\def\csname v4@ra.tgt.fefet.lo\endcsname{0.55}
\expandafter\def\csname v4@ra.tgt.fefet.prhi.hi\endcsname{0.63}
\expandafter\def\csname v4@ra.tgt.fefet.prhi.lo\endcsname{0.00}
\expandafter\def\csname v4@ra.tgt.int\endcsname{1.45}
\expandafter\def\csname v4@ra.tgt.knee\endcsname{2.09}
\expandafter\def\csname v4@ra.tgt.knee.hi\endcsname{2.34}
\expandafter\def\csname v4@ra.tgt.knee.lo\endcsname{1.99}
\expandafter\def\csname v4@ra.tgt.model.knee\endcsname{Qwen3.5-4B}
\expandafter\def\csname v4@ra.tgt.pcm.hi\endcsname{9.06}
\expandafter\def\csname v4@ra.tgt.pcm.lo\endcsname{2.80}
\expandafter\def\csname v4@ra.tgt.q4.r25\endcsname{0.66}
\expandafter\def\csname v4@ra.tgt.reram.fint\endcsname{64}
\expandafter\def\csname v4@ra.tgt.reram.fknee\endcsname{80}
\expandafter\def\csname v4@ra.tgt.reram.hi\endcsname{3.30}
\expandafter\def\csname v4@ra.tgt.reram.lo\endcsname{0.33}
\expandafter\def\csname v4@ra.tgt.reram.prhi.hi\endcsname{0.86}
\expandafter\def\csname v4@ra.tgt.reram.prhi.lo\endcsname{0.40}
\expandafter\def\csname v4@ra.tgt.sram.fint\endcsname{86}
\expandafter\def\csname v4@ra.tgt.sram.fknee\endcsname{100}
\expandafter\def\csname v4@ra.tgt.sram.hi\endcsname{2.00}
\expandafter\def\csname v4@ra.tgt.sram.lo\endcsname{0.20}
\expandafter\def\csname v4@ra.tw.fefet.hi\endcsname{5.2}
\expandafter\def\csname v4@ra.tw.fefet.lo\endcsname{1.5}
\expandafter\def\csname v4@ra.tw.q4.fefet\endcsname{5.2}
\expandafter\def\csname v4@ra.tw.q4.fefet.hi\endcsname{7.2}
\expandafter\def\csname v4@ra.tw.q4.fefet.lo\endcsname{3.3}
\expandafter\def\csname v4@ra.tw.q7.fefet\endcsname{3.5}
\expandafter\def\csname v4@ra.tw.q7.fefet.hi\endcsname{5.2}
\expandafter\def\csname v4@ra.tw.q7.fefet.lo\endcsname{2.0}
\expandafter\def\csname v4@ra.tw.q9.fefet\endcsname{1.5}
\expandafter\def\csname v4@ra.tw.q9.fefet.hi\endcsname{2.8}
\expandafter\def\csname v4@ra.tw.q9.fefet.lo\endcsname{0.1}
\expandafter\def\csname v4@ra.tw.sram.hi\endcsname{1.3}
\expandafter\def\csname v4@ra.tw.sram.lo\endcsname{$-$0.8}

\title{Can LLMs Survive Analog In-Memory Computing Without Retraining?}

\author{%
\IEEEauthorblockN{%
Ant\'onio Faria\,\orcidlink{0009-0000-0550-9920}\IEEEauthorrefmark{1}\IEEEauthorrefmark{2}\IEEEauthorrefmark{3},
Pedro G. Morais\,\orcidlink{0000-0002-1995-7879}\IEEEauthorrefmark{2}\IEEEauthorrefmark{3},
Patrick Murray\,\orcidlink{0000-0001-6349-7761}\IEEEauthorrefmark{1},
Jo\~ao L. Vila\c{c}a\,\orcidlink{0000-0002-4196-5357}\IEEEauthorrefmark{2}\IEEEauthorrefmark{3}}
\IEEEauthorblockA{\IEEEauthorrefmark{1}Technological University of the Shannon (TUS), Limerick, Ireland}
\IEEEauthorblockA{\IEEEauthorrefmark{2}2Ai -- Applied Artificial Intelligence Laboratory, School of Technology,\\
Polytechnic University of C\'avado and Ave (UPCA), Barcelos, Portugal}
\IEEEauthorblockA{\IEEEauthorrefmark{3}Intelligent Systems Associate Laboratory (LASI), Guimar\~aes, Portugal\\
Corresponding author: Ant\'onio Faria, \texttt{afaria@ipca.pt}}}

\begin{document}
\maketitle

\begin{abstract}
Analog in-memory computing (AIMC) could cut the energy of large language
model (LLM) inference by computing matrix--vector products inside memory
arrays, but its arithmetic is noisy, and whether a published checkpoint can
be programmed into such hardware without retraining is unknown. We address
this with a pre-registered simulation study: \V{meta.runs} simulated chips,
seven LLMs of 0.8 to 9 billion parameters, and five memory technologies
(SRAM, CMOS, FeFET, ReRAM, PCM), evaluated on held-out GSM8K. We find that
each model of 2B parameters or more has a sharp threshold in
\emph{per-access read noise}: accuracy
is flat below it and collapses over a two- to three-fold rise. Measured on
one technology, this threshold outperforms a single SNR threshold shared
across models at predicting the survival class on all five: in an
exploratory analysis it classifies \V{ra.pred.nf.dose} of
\V{ra.pred.nf.n} conditions above the accuracy floor correctly, against
\V{ra.pred.nf.snr} (difference \V{ra.pred.nf.diff}, 95\,\% CI
\V{ra.pred.nf.diff.lo}--\V{ra.pred.nf.diff.hi}). It is also consistent
with the lifetime failure of PCM, whose read noise grows as it drifts. At
the centre of the read-noise range documented for each technology,
\V{count.big.survive} of \V{count.big.have} conditions with models of four
billion parameters or more retain at least 90\,\% of clean accuracy on
SRAM, CMOS, FeFET and ReRAM, with no retraining. Whether they do so on a
real array depends on its read noise: all of these models are predicted to
survive if read noise one month after programming stays below about
\V{ra.tgt.int}--\V{ra.tgt.knee}$\times10^{-3}$ (exploratory), which
covers most or all of the documented SRAM and CMOS ranges but only the
lower part of the FeFET and ReRAM ranges. Models of similar size differ in threshold by
up to a factor of two, the input-converter requirement
(\V{req.dac.lo}--\V{req.dac.hi} bits) is set by the model's tolerance to
quantisation, and the two largest autoregressive models fail
\emph{silently}, producing well-formed, terminated but wrong answers well
before a gibberish detector would flag them. \end{abstract}

\begin{IEEEkeywords}
analog in-memory computing, large language models, read noise, robustness, pre-registration
\end{IEEEkeywords}

\section{Introduction}

LLM inference is dominated by the cost of moving weights between memory
and compute. Analog in-memory computing removes that traffic by storing
each weight as a device conductance and letting the array compute
matrix--vector products (MVMs) in place~\cite{sebastian2020memory}. Chips
with millions of phase-change or resistive devices already run
convolutional and recurrent networks~\cite{legallo2023hermes,ambrogio2023analog,wan2022neurram}.
The price is imprecise arithmetic: devices are programmed with error and
drift, every read is noisy, and data converters at the array boundary
limit resolution.

The established remedy is hardware-aware training with noise in the
loop~\cite{rasch2023hwa,joshi2020accurate}, recently scaled to LLMs of a
few billion parameters~\cite{buchel2025analog}. Retraining requires the
training data and a faithful model of the target chip, and must be repeated
for every chip generation. Programming a published checkpoint \emph{once},
unmodified, would be far simpler, but it is not known when that works. Prior
studies fix one or two noise models and treat device error mainly as a
static perturbation of the weights~\cite{buchel2025analog,hou2025norav,rahman2026math}.
None separates the noise drawn afresh at every read from the error
programmed once, varies technology and decoder together, or follows a chip
over its lifetime.

Simulation can settle the question only if the analysis is fixed before
the outcome is seen: a simulator has dozens of parameters, and within their
plausible range the outcome swings from full accuracy to none. We therefore
validated our simulator in a discovery phase, then registered hypotheses,
survival criterion, conditions, stopping rules and analysis code before a
confirmatory phase on problems no analog run had touched.
Our contributions are:
\begin{itemize}
\item \textbf{A sharp, model-specific threshold.} For every model we
measure a pre-registered dose curve of accuracy against per-access read
noise and show that every model of 2B parameters or more has a plateau
and a cliff (Section~\ref{sec:threshold}).
\item \textbf{A threshold that transfers.} In an exploratory analysis,
the threshold measured on one technology outperforms a single SNR threshold
shared across models at predicting the survival class on all five
(\V{ra.pred.nf.dose} of \V{ra.pred.nf.n} conditions above the accuracy
floor, against \V{ra.pred.nf.snr}; Section~\ref{sec:predict}), so read
noise is the first parameter a technology should report.
\item \textbf{What sets the threshold.} Models of similar size differ
in threshold by up to a factor of two; under per-access read noise, decoder
class alone does not predict this; and the input-converter requirement is
set by the model's tolerance to quantisation
(Sections~\ref{sec:what}--\ref{sec:conv}).
\item \textbf{Failure modes and cost.} The two largest autoregressive models fail silently, and a gibberish
detector catches failure only far beyond the threshold; in our drift model,
PCM fails through read-noise growth; and the remaining analog energy is
dominated by digital attention, not converters (Sections~\ref{sec:age}--\ref{sec:energy}).
Below the threshold, problems with long solutions are lost first, while
on sourced SRAM an analog chip turns over problems at the rate of an
eight-bit digital model, and on sourced FeFET it loses
\V{ra.tw.fefet.lo}--\V{ra.tw.fefet.hi} points more (exploratory;
Section~\ref{sec:items}).
\end{itemize}
We report the registered hypotheses that failed as such
(Appendix~\ref{app:hyp}).

\section{Background and related work}
\label{sec:related}

\paragraph{Static and dynamic error.} An AIMC tile stores a weight block
$W$ as conductances and computes $y=Wx$ in one step. Its errors are of two
kinds. \emph{Static} errors (quantisation to the cell precision, stuck
cells, programming error, tile-gain variation, conductance drift) are drawn
once when a chip is programmed and fixed in its weights. \emph{Dynamic}
errors are drawn again at every MVM: read noise on each tile's partial
sum, and rounding and clipping in the input (DAC) and output (ADC)
converters. A model evaluated under static noise alone sees one perturbed
network; under read noise it sees a new perturbation at every token and
every layer.

\paragraph{Robustness of pretrained LLMs to analog noise.} Several
studies perturb pretrained LLMs with analog-style noise, each under one
noise model. B\"uchel et al.~\cite{buchel2025analog} showed that an
off-the-shelf 3.8B model loses about a quarter of its GSM8K accuracy under
PCM programming noise alone. NORA~\cite{hou2025norav} found, for word
prediction on one PCM technology, that LLMs tolerate weight noise but not
noise and quantisation at the array boundary. Rahman et
al.~\cite{rahman2026math} showed for two mathematical LLMs that analog
weight noise alters solution traces and output format more often than it
introduces arithmetic errors, and Rahman and Qian~\cite{rahman2026attention}
found the query, key and value projections the most vulnerable sub-module
of transformer models; both apply all noise sources of a PCM model
together. Wu et al.~\cite{wu2026memristor} showed that static block-wise
noise degrades the mathematical reasoning of models of 0.6 to 1.7B
parameters and lengthens their outputs. Feng et al.~\cite{feng2026dlm}
found diffusion LLMs more tolerant than autoregressive ones under static,
chip-calibrated noise. Su et al.~\cite{su2026massive} describe activation
spikes before the full-attention layers of hybrid Qwen3.5 models, a
property of clean models that might bear on differences in tolerance
between model families; we do not test it.

\paragraph{Recovering accuracy.} Hardware-aware training restores accuracy
but needs the training data and a model of the chip~\cite{joshi2020accurate,rasch2023hwa}.
Spoon et al.~\cite{spoon2021transformer} kept BERT close to software
accuracy after a month of PCM drift, and B\"uchel et
al.~\cite{buchel2025analog} scaled hardware-aware training to
\emph{analog foundation models} of a few billion parameters. Low-rank
adapters trained on frozen analog weights reduce the
cost~\cite{li2025ahwalora,wu2025halora,li2026robust}. Karfakis and
Gupta~\cite{karfakis2026retraining} recovered most of the accuracy of
pretrained models up to 14B parameters without retraining, by input
centring and array-aware Hadamard rotations. We ask the prior question: at
which read noise is no recovery needed?

\paragraph{What stays digital.} LionHeart~\cite{lammie2025lionheart} maps
layers to analog or digital tiles under an accuracy budget; Leroux et
al.~\cite{leroux2025gaincell} propose analog gain-cell attention; Feng et
al.~\cite{feng2026kvcache} protect an analog key--value cache by keeping
selected tokens digital; and B\"uchel et al.~\cite{buchel2025moe} argue
that mixture-of-experts LLMs suit three-dimensional analog memory. We keep
attention digital and estimate what that costs
(Section~\ref{sec:energy}).

\paragraph{Noise models and precision limits.} Gonugondla et
al.~\cite{gonugondla2020limits} showed that the accuracy of in-memory
computing is capped by the compute SNR of the analog core; we measure that
requirement for LLMs (Eq.~\ref{eq:snr}). Spoon et
al.~\cite{spoon2021transformer} model PCM read noise including $1/f$
components and per-device drift; our white read-noise model is simpler.

We differ from these works in three ways: we vary read noise independently
of static error, across five technologies and three decoder classes; we
follow chips over a year of drift; and we fix the analysis in a
pre-registration before seeing the outcome.

\section{Study design}
\label{sec:design}

\begin{figure*}[t]
\centering
\resizebox{\linewidth}{!}{\begin{tikzpicture}[font=\scriptsize, >={Stealth[length=1.8mm]},
  col/.style={draw=black!45, rounded corners=2pt, fill=black!3,
              inner sep=3pt, align=left, anchor=north west},
  hd/.style={font=\footnotesize\bfseries, anchor=south west, inner sep=1pt},
  ex/.style={draw=blue!55!black, fill=blue!6, rounded corners=1.5pt,
             inner sep=2.2pt, text width=46mm, align=left, minimum height=5mm,
             anchor=north west},
  hy/.style={draw=orange!75!black, fill=orange!14, rounded corners=1pt,
             inner sep=1.2pt, font=\tiny\bfseries, anchor=west},
  hn/.style={draw=black!35, fill=black!6, rounded corners=1pt,
             inner sep=1.2pt, font=\tiny\bfseries, text=black!55, anchor=west},
  ar/.style={->, thick, black!55}]
\node[hd] at (0,0.05) {1\enspace Data};
\node[col, text width=52mm] (data) at (0,0) {%
  \textbf{GSM8K} math word problems: 500 for discovery, 819 held out for
  the confirmatory phase\\[2pt]
  \textbf{Secondary tasks}: IFEval, ARC-Challenge\\[2pt]
  \textbf{ADC calibration}: 256 training prompts};
\node[hd] at (6.15,0.05) {2\enspace Models (unmodified)};
\node[col, text width=53mm] (mod) at (6.15,0) {%
  \textbf{Hybrid attention}: Qwen3.5 0.8B, 2B, 4B, 9B\\[2pt]
  \textbf{Full attention}: Qwen2.5-7B\\[2pt]
  \textbf{Masked diffusion}: Dream-7B (from Qwen2.5-7B), LLaDA-8B (from
  scratch)\\[2pt]
  No retraining or fine-tuning};
\node[hd] at (12.4,0.05) {3\enspace Simulated analog hardware};
\node[col, text width=54mm] (hw) at (12.4,0) {%
  \textbf{Technologies}: SRAM, CMOS, FeFET, ReRAM, PCM, each at a stress
  and a sourced read noise\\[2pt]
  \textbf{Per chip}: $256\times256$ tiles, cell bits, faults, programming
  error, drift\\[2pt]
  \textbf{Per access}: DAC, read noise $\sigread$, ADC\\[2pt]
  Up to five chips per condition};
\draw[ar] (data.north east) ++(0,-0.6) -- ++(0.45,0);
\draw[ar] (mod.north east) ++(0,-0.6) -- ++(0.45,0);
\node[fit=(data)(mod)(hw), inner sep=0pt] (r1) {};
\coordinate (r2) at ([yshift=-7mm]r1.south west);
\node[hd] at ([yshift=0.5mm]r2) {4\enspace Experiments, tagged with the hypothesis each tests};
\node[ex] (e1) at (r2) {\textbf{Read-noise dose curve} on FeFET};
\node[ex, below=1mm of e1.south west, anchor=north west] (e2) {\textbf{Survival map}: 5 technologies $\times$ 2 settings};
\node[ex, below=1mm of e2.south west, anchor=north west] (e3) {\textbf{Converter sweeps}: DAC, ADC vs.\ digital twin};
\node[ex, below=1mm of e3.south west, anchor=north west] (e4) {\textbf{Ageing}: fresh, 1 month, 1 year, $\pm$ renorm.};
\node[ex] (e5) at ([xshift=6.15cm]r2) {\textbf{Placement}: one module class kept digital};
\node[ex, below=1mm of e5.south west, anchor=north west] (e6) {\textbf{Reasoning} on/off; \textbf{halved} FeFET noise};
\node[ex, below=1mm of e6.south west, anchor=north west] (e7) {\textbf{Energy} per token: analog vs.\ GPU};
\node[hy] at ([xshift=1.2mm]e1.east) {primary};
\node[hy] (t2) at ([xshift=1.2mm]e2.east) {H1}; \node[hy] at ([xshift=0.8mm]t2.east) {H3b};
\node[hy] (t3) at ([xshift=1.2mm]e3.east) {H1}; \node[hy] at ([xshift=0.8mm]t3.east) {H2};
\node[hy] at ([xshift=1.2mm]e4.east) {H4};
\node[hy] at ([xshift=1.2mm]e5.east) {H3a};
\node[hy] (t6) at ([xshift=1.2mm]e6.east) {H3c}; \node[hy] at ([xshift=0.8mm]t6.east) {H3e};
\node[hy] at ([xshift=1.2mm]e7.east) {H5};
\node[hd] at ([xshift=12.4cm,yshift=0.5mm]r2) {5\enspace Outcomes};
\node[col, text width=54mm] (out) at ([xshift=12.4cm]r2) {%
  \textbf{Retained fraction} $R=A_\mathrm{analog}/A_\mathrm{clean}$\\[2pt]
  \textbf{Class}: survives $R\ge0.9$; degraded $0.5\le R<0.9$;
  fails $R<0.5$\\[2pt]
  \textbf{Thresholds}: $x_{50}$, $x_{90}$ in $\sigread$\\[2pt]
  \textbf{Failure mode}: silent, loop, gibberish\\[2pt]
  95\,\% hierarchical bootstrap over chips and problems};
\draw[ar] (mod.south) -- (mod.south |- e5.north);
\draw[ar] (12.05,0 |- e7.east) -- (out.west |- e7.east);
\node[fit=(e4)(e7)(out), inner sep=0pt] (r2b) {};
\node[draw=black!45, fill=black!3, rounded corners=2pt, inner sep=3pt,
      text width=172mm, align=center, anchor=north west]
  at ([yshift=-3mm]r2b.south west)
  {\textbf{Discovery phase} (simulator built, checked against two published results)
   \;$\rightarrow$\; \textbf{pre-registration} (hypotheses, conditions, chips,
   stopping rules, code)\;$\rightarrow$\; \textbf{confirmatory phase}:
   \V{meta.runs} runs, \V{meta.cells} conditions, \V{meta.answers} scored answers};
\end{tikzpicture}}
\caption{Study overview. Seven unmodified LLMs (2) answer GSM8K problems
(1) on simulated analog chips of five technologies (3). Each experiment (4)
varies one factor; its tag names the pre-registered hypothesis it tests.
The read-noise dose curve is the primary estimate. Every condition is scored by the retained
fraction of clean accuracy and classed by it (5).}
\label{fig:overview}
\end{figure*}
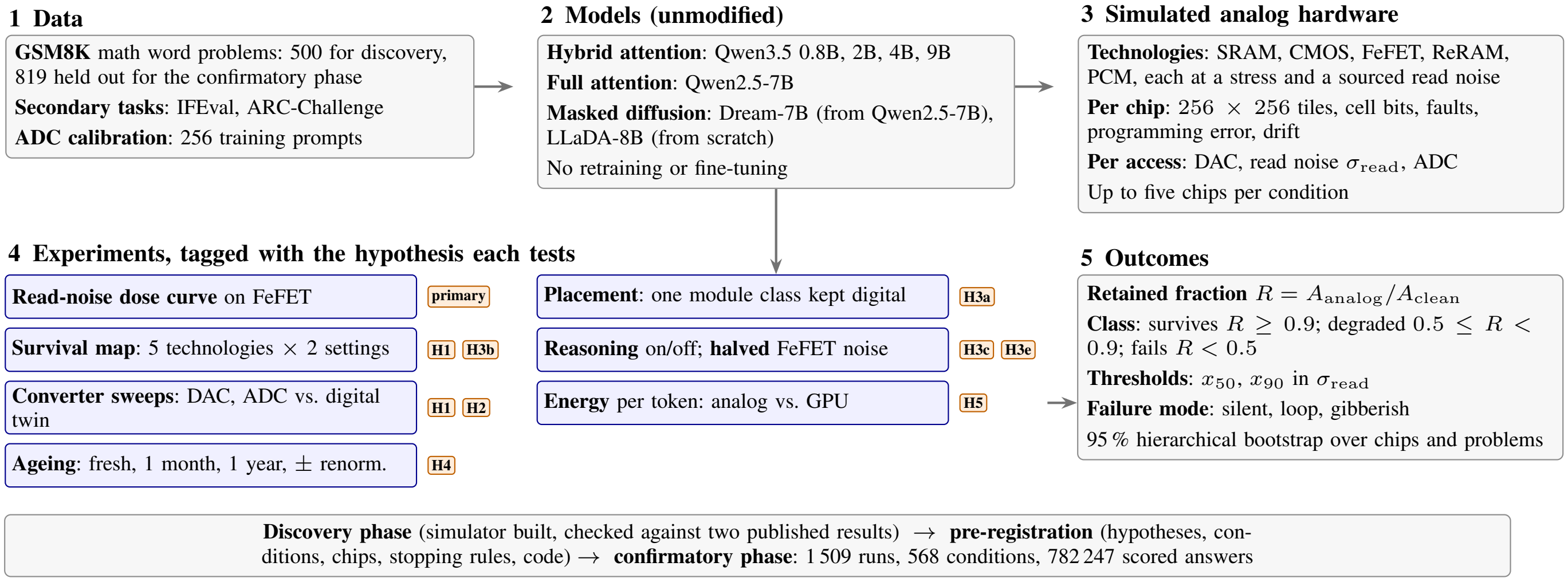

Figure~\ref{fig:overview} summarises the study: the data, the models, the
simulated hardware, the experiments with the hypothesis each one tests,
and the outcomes.

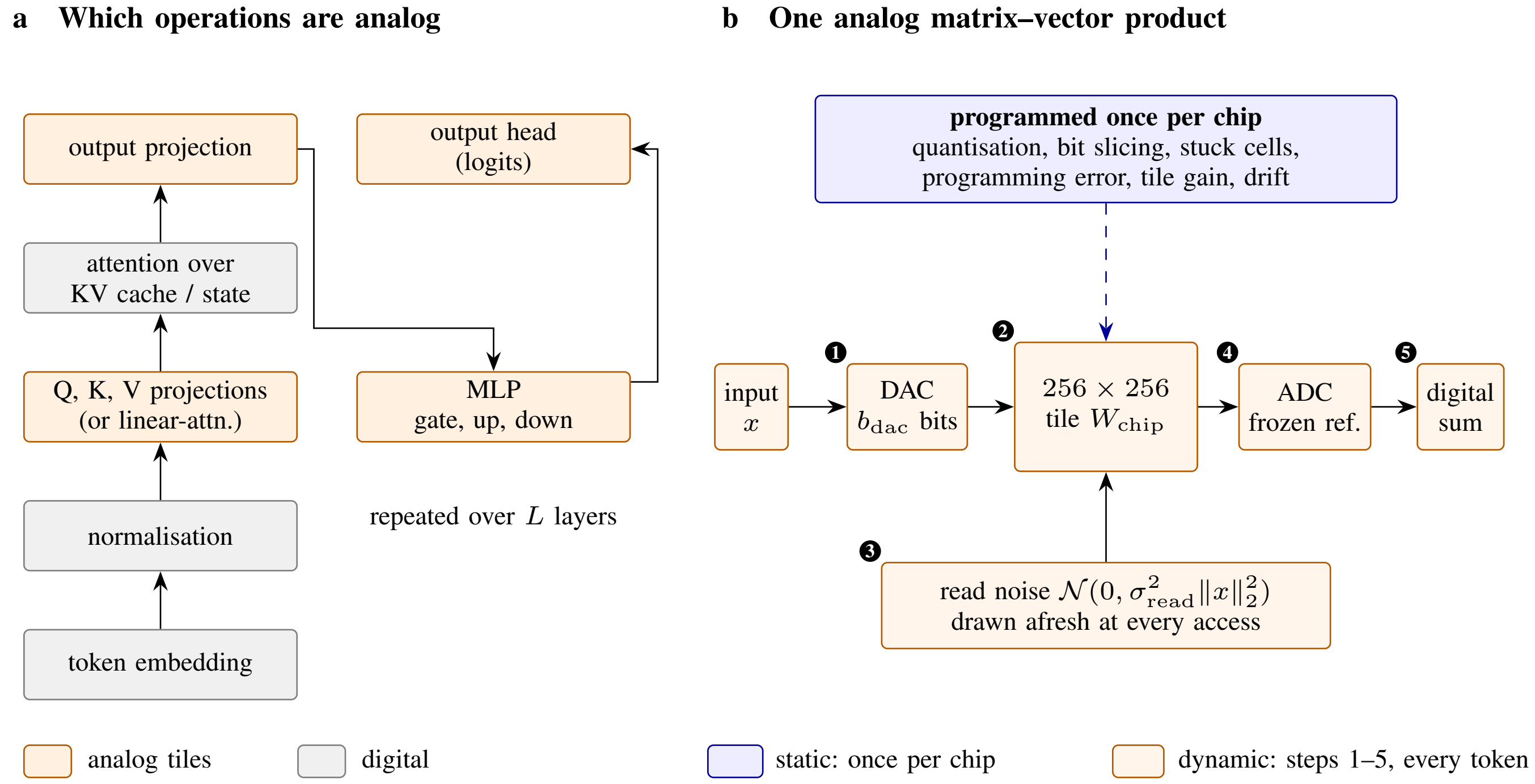
\begin{figure*}[t]
\centering
\resizebox{\linewidth}{!}{\begin{tikzpicture}[font=\footnotesize, >={Stealth[length=1.8mm]},
  an/.style={draw=orange!70!black, fill=orange!12, rounded corners=1.5pt,
             minimum height=6.5mm, text width=24mm, align=center, inner sep=2pt,
             font=\scriptsize},
  dg/.style={draw=black!50, fill=black!6, rounded corners=1.5pt,
             minimum height=6.5mm, text width=24mm, align=center, inner sep=2pt,
             font=\scriptsize},
  st/.style={draw=blue!60!black, fill=blue!7, rounded corners=1.5pt,
             align=center, inner sep=3pt, font=\scriptsize},
  dy/.style={draw=orange!70!black, fill=orange!8, rounded corners=1.5pt,
             minimum height=8mm, align=center, inner sep=2.5pt, font=\scriptsize},
  num/.style={circle, fill=black, text=white, inner sep=0.5pt,
              font=\tiny\bfseries},
  lab/.style={font=\footnotesize\bfseries, anchor=west}]
\node[lab] at (0,6.0) {a\quad Which operations are analog};
\node[dg] (emb) at (1.5,0.0) {token embedding};
\node[dg] (n1)  at (1.5,1.2) {normalisation};
\node[an] (qkv) at (1.5,2.4) {Q, K, V projections\\(or linear-attn.)};
\node[dg] (att) at (1.5,3.6) {attention over\\KV cache / state};
\node[an] (o)   at (1.5,4.8) {output projection};
\node[an] (mlp) at (4.6,2.4) {MLP\\gate, up, down};
\node[an] (head) at (4.6,4.8) {output head\\(logits)};
\draw[->] (emb)--(n1); \draw[->] (n1)--(qkv); \draw[->] (qkv)--(att);
\draw[->] (att)--(o);
\draw[->] (o.east) -- ++(0.15,0) |- ([yshift=4mm]mlp.north) -- (mlp.north);
\draw[->] (mlp.north east) ++(0,-0.1) -- ++(0.25,0) |- (head.east);
\node[font=\scriptsize, anchor=north] at (4.6,1.6) {repeated over $L$ layers};
\node[an, text width=3mm, minimum height=3mm] at (0.45,-0.9) {};
\node[anchor=west, font=\scriptsize] at (0.7,-0.9) {analog tiles};
\node[dg, text width=3mm, minimum height=3mm] at (3.0,-0.9) {};
\node[anchor=west, font=\scriptsize] at (3.25,-0.9) {digital};
\node[lab] at (6.6,6.0) {b\quad One analog matrix--vector product};
\node[st, text width=52mm] (prog) at (10.3,4.8)
  {\textbf{programmed once per chip}\\quantisation, bit slicing, stuck cells,
   programming error, tile gain, drift};
\node[dy] (x)   at (7.0,2.4) {input\\$x$};
\node[dy] (dac) at (8.45,2.4) {DAC\\$b_\mathrm{dac}$ bits};
\node[dy, minimum width=17mm, minimum height=12mm] (arr) at (10.3,2.4)
  {$256\times256$\\tile $W_\mathrm{chip}$};
\node[dy] (adc) at (12.15,2.4) {ADC\\frozen ref.};
\node[dy] (sum) at (13.6,2.4) {digital\\sum};
\node[dy, text width=40mm] (rn) at (10.3,0.55)
  {read noise $\mathcal N(0,\sigread^2\lVert x\rVert_2^2)$\\drawn afresh at every access};
\draw[->] (x)--(dac); \draw[->] (dac)--(arr); \draw[->] (arr)--(adc);
\draw[->] (adc)--(sum);
\draw[->] (rn.north) -- (arr.south);
\draw[->, dashed, blue!60!black] (prog.south) -- (arr.north);
\node[num] at ([xshift=-1mm,yshift=1mm]dac.north west) {1};
\node[num] at ([xshift=-1mm,yshift=1mm]arr.north west) {2};
\node[num] at ([xshift=-1mm,yshift=1mm]rn.north west) {3};
\node[num] at ([xshift=-1mm,yshift=1mm]adc.north west) {4};
\node[num] at ([xshift=-1mm,yshift=1mm]sum.north west) {5};
\node[st, text width=3mm, minimum height=3mm] at (6.85,-0.9) {};
\node[anchor=west, font=\scriptsize] at (7.1,-0.9) {static: once per chip};
\node[dy, text width=3mm, minimum height=3mm] at (10.6,-0.9) {};
\node[anchor=west, font=\scriptsize] at (10.85,-0.9) {dynamic: steps 1--5, every token};
\end{tikzpicture}}
\caption{Simulated analog inference. \textbf{a.} Every linear
layer of the decoder, including the output head, runs on analog tiles;
embeddings, normalisation and attention over the key--value cache stay
digital. \textbf{b.} Static errors are drawn once per chip. At every
access the input is converted (1), multiplied in the array (2), perturbed by
read noise drawn afresh (3), converted per tile and column against a frozen
reference (4), and summed digitally over tiles (5).}
\label{fig:design}
\end{figure*}

\paragraph{Simulator.} Each model is programmed once per simulated chip
(Figure~\ref{fig:design}). Weights are cut into $256\times256$ tiles,
quantised to the cell precision of the technology, and perturbed by stuck
cells, programming error, tile-gain variation and drift. Every subsequent
MVM passes through a DAC, the array, additive read noise
$\mathcal N(0,\sigread^2\lVert x\rVert_2^2)$ on each tile's partial sum, and
one ADC per tile and column with a reference frozen on 256 calibration
prompts. Nothing is retrained. Because a tile's weights have typical
magnitude $\Rp$ (their RMS value), the quality of one analog product is
set by its signal-to-noise ratio
\begin{equation}
\mathrm{SNR}=\Rp/\sigread .
\label{eq:snr}
\end{equation}

\paragraph{Models and technologies.} Seven unmodified instruction-tuned
checkpoints span three decoder classes (Table~\ref{tab:models}): four
sizes of one hybrid-attention family (Qwen3.5 0.8B, 2B, 4B,
9B~\cite{qwen35}), a full-attention model
(Qwen2.5-7B~\cite{qwen25}), and two masked-diffusion models, one
initialised from Qwen2.5-7B (Dream-7B~\cite{ye2025dreamv}) and one trained
from scratch (LLaDA-8B~\cite{nie2025llada}). Each technology is a preset
(Table~\ref{tab:presets}) run at two read-noise settings that differ in
nothing else: a \emph{stress} value assigned before a literature survey,
and a \emph{sourced} value from published macro measurements,
\V{stress.ratio.lo}--\V{stress.ratio.hi}$\times$ lower.

\paragraph{Outcome.} The primary outcome is exact-match accuracy $A$ on
819 held-out GSM8K problems~\cite{cobbe2021gsm8k}, expressed as the
retained fraction of the model's own clean accuracy,
\begin{equation}
R = A_\mathrm{analog}/A_\mathrm{clean} .
\label{eq:ret}
\end{equation}
A condition \emph{survives} if $R\ge0.9$ and it terminates answers as often
as the clean model, is \emph{degraded} for $0.5\le R<0.9$, and
\emph{fails} below $0.5$. The read-noise threshold $x_{50}$ ($x_{90}$) is
the $\sigread$ at which a logistic fitted to $R(\sigread)$ crosses $0.5$
($0.9$).

\paragraph{Pre-registered hypotheses.} Besides the primary estimate, one
read-noise dose curve per model, the pre-registration fixed the hypotheses
below; their verdicts are in Appendix~\ref{app:hyp}:
\begin{itemize}[leftmargin=2.2em]
\item[H1] \emph{Converters dominate.} On every technology, with converters
at the specification the SRAM control survives, device weight error costs
less accuracy than removing two bits from either converter.
\item[H2] \emph{Analog knee equals digital knee.} For each model and
converter, the bit width at which accuracy falls to half of clean lies
within one bit of that of a noiseless digital twin with the same weight
precision.
\item[H3] \emph{Architecture.} (a) Which Qwen3.5 module class, kept
digital, recovers the most accuracy per digital parameter, and whether
Qwen2.5-7B degrades less than a Qwen3.5 model of similar size (both
two-sided); (b) diffusion decoders retain more than their autoregressive
counterpart; (c) reasoning mode lowers tolerance; (e) halving FeFET read
noise restores accuracy in every model.
\item[H4] \emph{Lifetime.} With per-tile renormalisation, accuracy after one
month and one year is equivalent to fresh; without it, it is not on
technologies that drift.
\item[H5] \emph{Energy.} At the converter specification a model needs,
estimated analog energy per token is below measured GPU energy per token.
\end{itemize}

\paragraph{Pre-registration and validation.} The hypotheses, the
manifest of conditions, replication counts (five chips per headline
condition), a futility stopping rule and the analysis code were fixed in a
time-stamped pre-registration (Appendix~\ref{app:hyp}). The record holds
\V{meta.runs} runs (\V{meta.cells} conditions, \V{meta.answers} scored
answers, \V{meta.gpuh} A100 GPU-hours). Before the confirmatory phase the
simulator reproduced two external results it was not tuned to: the
input-converter knee of Qwen2.5-7B agrees within \disc{0.09} bit with
AIHWKit-Lightning~\cite{buchel2024aihwkitl}, and the off-the-shelf result of
B\"uchel et al.~\cite{buchel2025analog} is matched (\disc{63.6}\,\% against
their \disc{58.5}\,$\pm$\,\disc{8.1}\,\%). All intervals are 95\,\%
hierarchical bootstrap intervals over chips and problems
(\V{meta.nboot} resamples).

\section{Results}
\label{sec:results}

\subsection{Each model has a sharp read-noise threshold}
\label{sec:threshold}

\begin{figure*}[t]
\centering
\includegraphics[width=\linewidth]{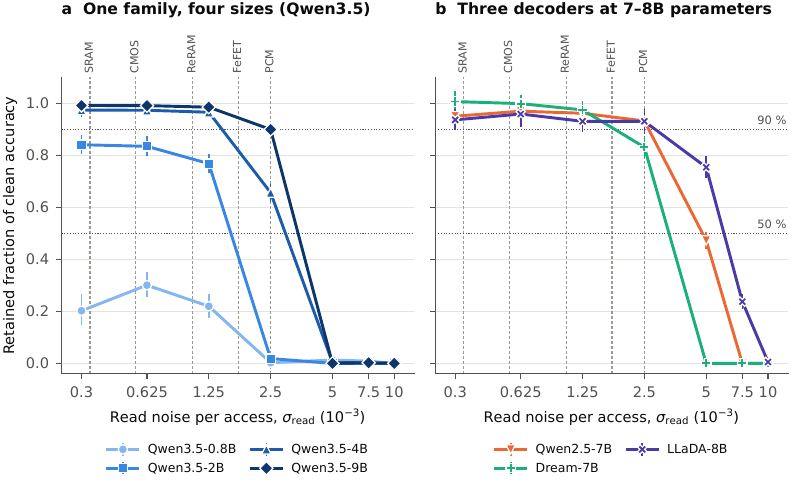}
\caption{Every model has a read-noise threshold. Retained
fraction $R$ as read noise per access is varied on the FeFET preset,
everything else fixed (one month after programming, renormalised).
\textbf{a.} Four sizes of one family. \textbf{b.} An autoregressive
model, the diffusion model initialised from it, and a diffusion model
trained from scratch. Vertical lines: sourced read noise of each
technology. Bars: 95\,\% bootstrap intervals.}
\label{fig:dose}
\end{figure*}

The pre-registered primary estimate is a dose curve: read noise alone is
varied over a \V{dose.fold}-fold range on the FeFET preset, covering the
published values of all five technologies (Figure~\ref{fig:dose}). Every
model of 2B parameters or more shows a plateau and then a cliff. Qwen3.5-2B retains
\V{dose.q2.fefet_v2_read00125} at $\sigread=1.25\times10^{-3}$ and
\V{dose.q2.fefet_v2_read0025} at twice that; Qwen2.5-7B retains
\V{dose.q7.fefet_v2_read0025}, \V{dose.q7.fefet_v2_read005} and
\V{dose.q7.fefet_v2_read0075} at $2.5$, $5$ and $7.5\times10^{-3}$.
Table~\ref{tab:summary} collects the thresholds. Qwen3.5-0.8B never
reaches half of its clean accuracy. A condition's outcome does not hinge
on the particular chip drawn. The median standard deviation of accuracy is
\V{ra.rr.sdchip} between chips (95\,\% CI
\V{ra.rr.sdchip.lo}--\V{ra.rr.sdchip.hi}) and \V{ra.rr.sdread}
(\V{ra.rr.sdread.lo}--\V{ra.rr.sdread.hi}) when one chip is re-read with
fresh read noise ($p=\V{ra.rr.p}$ for the difference; exploratory), and
the two kinds of run disagree on the same share of problems
(\V{ra.rr.dis.chip} and \V{ra.rr.dis.read}\,\%; difference
\V{ra.rr.dis.d} points, \V{ra.rr.dis.d.lo} to \V{ra.rr.dis.d.hi}). This
comparison measures the spread between chips, not the average cost of
programming error, and it has little power for chip effects smaller than
the read-noise spread itself (Section~\ref{sec:discussion}).

The registered hypothesis H3e placed the cliff higher: halving read noise
at the FeFET stress setting, from $10^{-2}$ to $5\times10^{-3}$, was to
restore every model. It restores \V{count.h3e.recovers} of
\V{count.h3e.have}, LLaDA-8B and Qwen2.5-7B, precisely the two models whose
$x_{50}$ lies at or above $5\times10^{-3}$.

\begin{table*}[t]
\caption{What each model tolerates. Clean GSM8K accuracy; $\Rp$,
median RMS weight of a $256\times256$ tile; $x_{50}$, $x_{90}$, read noise
at which the dose curve crosses 50\,\% and 90\,\% of clean accuracy, and
the SNR (Eq.~\ref{eq:snr}) at $x_{50}$; survives, number of the four
non-PCM sourced presets on which the model survives; converters, smallest
DAC/ADC resolution keeping 90\,\% of clean accuracy; energy, GPU energy
per token over the analog estimate (mid-range constants). --, not
defined.}
\label{tab:summary}
\centering\footnotesize
\setlength{\tabcolsep}{4pt}
\fit{\TabSummary}
\end{table*}

\subsection{The threshold predicts survival on five technologies}
\label{sec:predict}

\begin{figure*}[t]
\centering
\includegraphics[width=\linewidth]{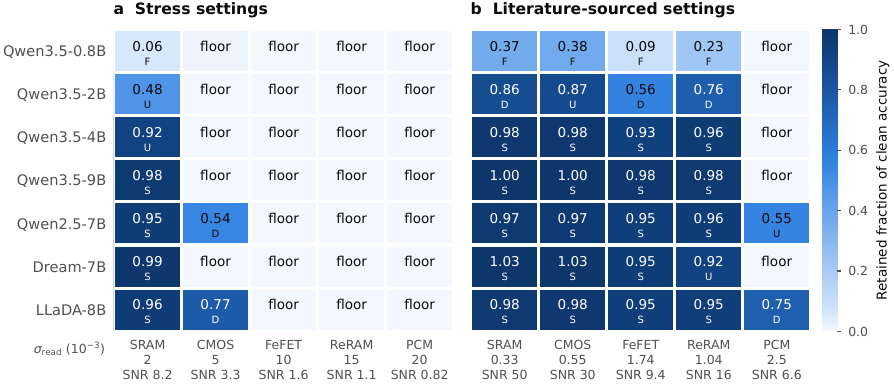}
\caption{Survival map one month after programming. Retained
fraction for each model and technology at the stress read noise
\textbf{a.} and at values from published macro measurements
\textbf{b.}; nothing else differs. Column labels give $\sigread$ and the
implied SNR for a median Qwen2.5-7B tile. S survives, D degraded, F fails,
U interval straddles a boundary, floor stopped by the futility rule. Mean
of five chips; intervals in Table~\ref{tab:survival}.}
\label{fig:survival}
\end{figure*}

If read noise decides, the dose curve measured on one technology should
predict the outcome on all of them. Figure~\ref{fig:survival} shows the
survival map one month after programming. The stress read noise of FeFET,
ReRAM and PCM ($10^{-2}$ and above) lies beyond every threshold, and
\V{count.stress.floor} of those \V{count.stress.total} conditions stopped
at the floor. At the sourced settings, which are the centres of documented ranges,
the read noise of SRAM, CMOS, ReRAM and FeFET lies below $x_{90}$ of every
model of four billion parameters or more, and \V{count.big.survive} of
these \V{count.big.have} conditions survive; the remaining one (Dream-7B on
ReRAM) is undetermined. These verdicts are conditional on the sourced
values, which for FeFET and ReRAM are not measurements
(Section~\ref{sec:discussion}).

\emph{A device target (exploratory).} Every model of four billion
parameters or more retains at least 90\,\% of clean accuracy if read noise
one month after programming is at most
\V{ra.tgt.int}--\V{ra.tgt.knee}$\times10^{-3}$. The band is set by the
least tolerant of these models, \V{ra.tgt.model.knee}: its lower end
interpolates the dose curve log-linearly (the rule used below), its upper
end is the fitted $x_{90}$ (95\,\% CI
\V{ra.tgt.knee.lo}--\V{ra.tgt.knee.hi}). On the measured grid, every such
model retains at least \V{ra.tgt.big.min125} at $1.25\times10^{-3}$, and
\V{ra.tgt.model.knee} \V{ra.tgt.q4.r25} at $2.5\times10^{-3}$. Against the
documented ranges at one month, on a log scale, the target covers
\V{ra.tgt.sram.fint}--\V{ra.tgt.sram.fknee}\,\% of the SRAM and CMOS range
($[\V{ra.tgt.sram.lo}, \V{ra.tgt.sram.hi}]\times10^{-3}$), the lower
\V{ra.tgt.reram.fint}--\V{ra.tgt.reram.fknee}\,\% of the ReRAM range
($[\V{ra.tgt.reram.lo}, \V{ra.tgt.reram.hi}]$), the lower
\V{ra.tgt.fefet.fint}--\V{ra.tgt.fefet.fknee}\,\% of the FeFET range
($[\V{ra.tgt.fefet.lo}, \V{ra.tgt.fefet.hi}]$), and none of the PCM range
after a month of drift ($[\V{ra.tgt.pcm.lo}, \V{ra.tgt.pcm.hi}]$). The
sourced FeFET value, \V{ra.tgt.fefet.c}$\times10^{-3}$, lies inside the
band: the margin $x_{90}/\sigread$ of \V{ra.tgt.model.knee} there is
\V{ra.margin.min} (\V{ra.margin.min.lo}--\V{ra.margin.min.hi}), the
smallest of any sourced verdict (largest \V{ra.margin.max}). If FeFET or
ReRAM arrays turn out to have read noise near the top of their documented
range, the dose curves predict that no model of four billion parameters or
more survives (predicted $R$ \V{ra.tgt.fefet.prhi.lo}--\V{ra.tgt.fefet.prhi.hi}
on FeFET and \V{ra.tgt.reram.prhi.lo}--\V{ra.tgt.reram.prhi.hi} on
ReRAM). Qwen3.5-9B,
for example, retains \V{retci.q9.sram_src} on SRAM, \V{retci.q9.fefet_v2_src}
on FeFET and \V{retci.q9.reram_v2_src} on ReRAM, with two-bit cells sliced
four ways, eight-bit DACs and frozen ADC references.

\begin{figure*}[t]
\centering
\includegraphics[width=\linewidth]{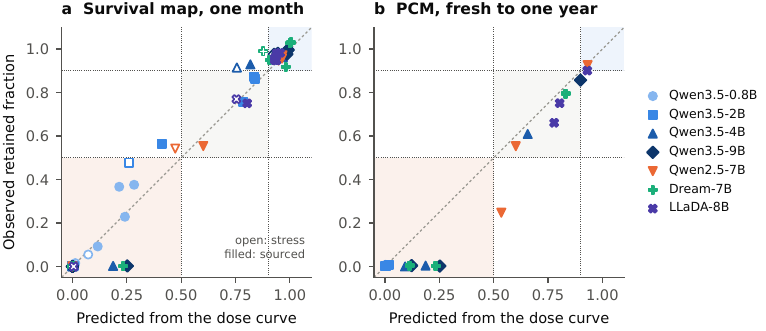}
\caption{The dose curve predicts survival on other technologies
and over a chip's lifetime. Each point is one condition: horizontal, $R$
read from the model's dose curve at the condition's read noise; vertical,
observed $R$. Shaded squares mark agreement of survival class.
\textbf{a.} Survival map at one month, without the stress FeFET column
(a point of the dose curve itself). \textbf{b.} Sourced PCM, fresh, one
month and one year. Exploratory analysis.}
\label{fig:predict}
\end{figure*}

We tested the prediction directly in an exploratory analysis declared after
the confirmatory data were in (not pre-registered;
Appendix~\ref{app:pred}). Each model's dose curve was interpolated at
the read noise each condition has one month after programming, and the
predicted class compared with the observed one
(Figure~\ref{fig:predict}a). Of the \V{ra.pred.all.n}
conditions, \V{ra.pred.nfloor} stopped at the accuracy floor, where any
rule that predicts failure is right; we therefore report the
\V{ra.pred.nf.n} conditions above the floor first. There the dose curves
classify \V{ra.pred.nf.dose} correctly. A single SNR threshold shared by
all models, tuned on the other six models and applied to the held-out
one, classifies \V{ra.pred.nf.snr}: the dose curves outperform it by
\V{ra.pred.nf.diff} conditions (95\,\% CI
\V{ra.pred.nf.diff.lo}--\V{ra.pred.nf.diff.hi}). Tuned on the same
conditions it is scored on, the shared threshold classifies
\V{ra.pred.nf.snrin} (difference \V{ra.pred.nf.diffin},
\V{ra.pred.nf.diffin.lo} to \V{ra.pred.nf.diffin.hi}), so the advantage
over an in-sample threshold is not resolved. Over all
\V{ra.pred.all.n} conditions the prediction is correct in
\V{count.pred.all.agree} (\V{count.pred.stress.agree}/\V{count.pred.stress.total}
stress, \V{count.pred.src.agree}/\V{count.pred.src.total} sourced),
against \V{ra.pred.all.snr} for the held-out shared threshold, with a
median absolute error of \V{pred.medabserr} in $R$. The \V{count.pred.miss} misses
are off by at most \V{pred.maxmiss}, and \V{count.pred.miss.under} of
\V{count.pred.miss} err in the same direction: the curve, measured on
FeFET with programming error, slightly \emph{under}-predicts the other
technologies. At the magnitudes reported for these technologies, read noise
is the binding constraint. The
result does not depend on the interpolation: linear in $\sigread$ gives
\V{count.pred.lin.agree}/\V{count.pred.lin.total}, nearest measured point
\V{count.pred.near.agree}/\V{count.pred.near.total}.

\subsection{What sets a model's threshold}
\label{sec:what}

\paragraph{Size helps, up to a point.} Within Qwen3.5, which shares one
architecture and training recipe, $x_{50}$ grows from
\V{x50pt.q2}$\times10^{-3}$ (2B) to \V{x50pt.q4} (4B) and \V{x50pt.q9}
(9B). Part of that gain is scale rather than robustness: read noise is
relative to the input norm, so its effect depends on $\Rp$. Expressed as
the SNR at $x_{50}$, the 2B needs \V{x50snr.q2}, but the 4B and 9B need
almost the same, \V{x50snr.q4} and \V{x50snr.q9}. In these units, size
buys tolerance up to about four billion parameters, and not beyond.

\paragraph{Model identity matters more.} Between models of similar size
the threshold differs more than across the family. Qwen2.5-7B ($x_{50}$
\V{x50pt.q7}$\times10^{-3}$) and LLaDA-8B (\V{x50pt.ll}) tolerate nearly
twice the read noise of Qwen3.5-9B (\V{x50pt.q9}). Under per-access read noise,
decoder class alone does not predict tolerance (H3b not supported):
LLaDA-8B, a diffusion model trained from scratch, is the most tolerant
model in the study, in line with Feng et al.~\cite{feng2026dlm}, who find
diffusion LLMs more tolerant under static noise, while Dream-7B, which
shares Qwen2.5-7B's architecture and initial weights, tolerates much less
than the model it was initialised from (\V{x50pt.dr}$\times10^{-3}$). Dream is sampled with four times as many denoising steps as LLaDA (512
against 128), each over a sequence up to twice as long (512 against 256
generated tokens), so it receives four to eight times the noisy accesses
per answer, and we cannot separate that exposure
from the model itself. The registered comparison of Qwen2.5-7B with the
Qwen3.5 model of matched size (H3a, second question;
Table~\ref{tab:h3aii}) agrees: between the two thresholds Qwen2.5-7B
retains far more (stress CMOS \V{aud.h3aii.cmos}; sourced PCM
\V{aud.h3aii.pcmsrc}). Answer length confounds this comparison:
Qwen3.5-9B writes longer clean answers (median \V{ra.len.q9} against
\V{ra.len.q7} tokens), and every token adds noisy accesses. In an
exploratory comparison that reweights problems to a common distribution of
clean answer length, the threshold difference persists: at
$\sigread=5\times10^{-3}$ Qwen3.5-9B loses \V{ra.len.b.std} points more
than Qwen2.5-7B (95\,\% CI \V{ra.len.b.std.lo}--\V{ra.len.b.std.hi};
\V{ra.len.b.raw} unmatched), so length accounts for about
\V{ra.len.b.shrink}\,\% of the gap (Qwen3.5-9B scored only
\V{ra.len.b.n9} problems there). Below the thresholds the comparison is
not interpretable: at $2.5\times10^{-3}$ the unmatched difference
(\V{ra.len.a.raw} points, \V{ra.len.a.raw.lo} to \V{ra.len.a.raw.hi})
changes sign once lengths are matched (\V{ra.len.a.std},
\V{ra.len.a.std.lo} to \V{ra.len.a.std.hi}), and we make no claim about
which model retains more there.

\paragraph{The smallest model fails for another reason.} With eight-bit
weights, realistic periphery and no device error or read noise at all,
Qwen3.5-0.8B retains only \V{twin.q08.fq_ref} of clean accuracy (2B:
\V{twin.q2.fq_ref}; Qwen2.5-7B: \V{twin.q7.fq_ref}). Its limit is the
fixed-point arithmetic of the array, not analog noise.

\subsection{Converter resolution is a property of the model}
\label{sec:conv}

\begin{figure*}[t]
\centering
\includegraphics[width=\linewidth]{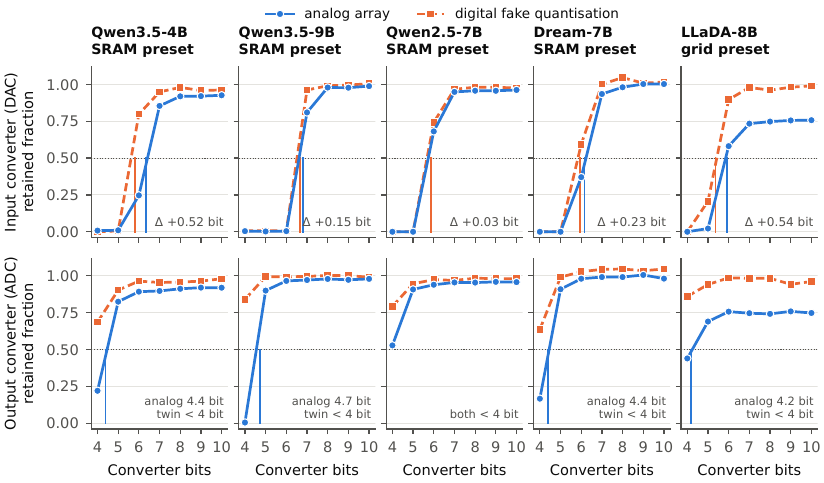}
\caption{The input-converter requirement belongs to the model.
$R$ against DAC resolution (top; ADC at 10 bits) and ADC resolution
(bottom; DAC at 8 bits), for the analog array and a digital twin with the
same quantisers and no device error or read noise. Ticks: fitted knees;
$\Delta$: analog minus digital knee.}
\label{fig:knees}
\end{figure*}

Sweeping the DAC with the ADC fixed gives a knee (half of clean accuracy)
at \V{range.dacknee} bits across the five models with a defined knee
(Figure~\ref{fig:knees}). A digital twin quantised identically, without
device error or read noise, has its knee within one bit of the analog one
in \V{count.h2dac.holds} of \V{count.h2dac.total} models (H2 supported for
the DAC); the analog knee is only \V{min.h2dac.diff}--\V{max.h2dac.diff}
bits higher. The requirement is thus set by the model's tolerance to
quantisation, not by the array: \V{req.dac.lo}--\V{req.dac.hi} DAC bits and
\V{req.adc.lo}--\V{req.adc.hi} ADC bits keep 90\,\% of clean accuracy. At
six DAC bits no model retains more than \V{max.dac6}. The ADC is more
forgiving under a frozen per-tile reference (knee at \V{range.adcknee}
bits). Whether device error or converter resolution costs more (H1)
depends on read noise, which is why H1 fails as worded
(Appendix~\ref{app:hyp}).

\subsection{Ageing moves a technology along the dose curve}
\label{sec:age}

H4 predicted that, with periodic per-tile renormalisation, accuracy after
one month and one year equals fresh accuracy, and that without it, it does
not (Appendix Figure~\ref{fig:lifetime}). On sourced FeFET the first half holds and
the second does not: \V{count.h4.fefet_v2_src.on.equivalent} of
\V{count.h4.fefet_v2_src.on.have} renormalised and
\V{count.h4.fefet_v2_src.off.equivalent} of
\V{count.h4.fefet_v2_src.off.have} unrenormalised comparisons are
equivalent to fresh. FeFET retention loss scales every weight of a layer by
the same factor (about \V{fefet.retloss.mo}\,\% after a month) and leaves
read noise unchanged, so the chip stays where it was on the dose curve.

PCM fails. Fresh, the larger models are degraded but functional
(Qwen2.5-7B \V{h4.q7.pcm_v2_src.fresh}, LLaDA-8B \V{h4.ll.pcm_v2_src.fresh});
after a month, even with renormalisation, none of the
\V{count.h4.pcm_v2_src.on.have} comparisons is equivalent to fresh.
Renormalisation removes the mean conductance loss but not the growth of
read noise as conductance falls, by \V{pcm.growth.mo}$\times$ after a month
and \V{pcm.growth.yr}$\times$ after a year. That moves sourced PCM from
$2.5\times10^{-3}$ to \V{pcm.src.sigma.mo}$\times10^{-3}$, past the
threshold of every model except \V{pcm.x50above.names}, exactly the two
that stay above the floor. Read at the aged read noise, the dose curve
predicts \V{count.predlife.agree} of \V{count.predlife.total} lifetime
outcomes (Figure~\ref{fig:predict}b); at the fresh value, only
\V{count.pred.pcmfresh.agree} of \V{count.pred.pcmfresh.total}.

\subsection{How models fail: silence, loops and gibberish}
\label{sec:silent}

\begin{figure*}[t]
\centering
\includegraphics[width=\linewidth]{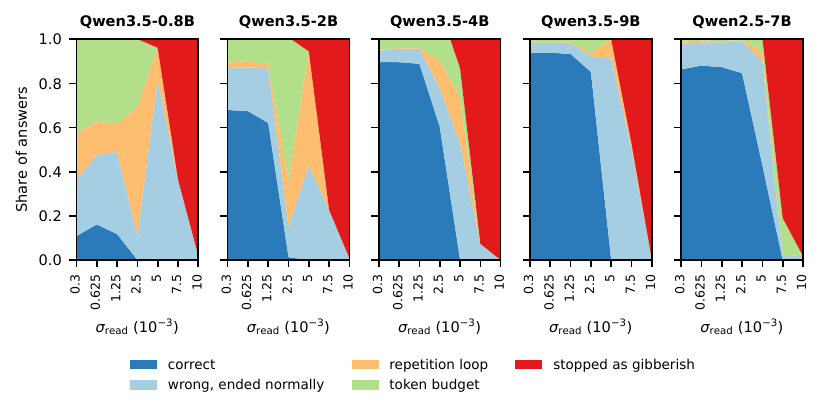}
\caption{How answers fail as read noise rises (FeFET dose grid, one month,
all chips pooled). Each answer is correct, wrong but ended normally,
caught in a repetition loop, cut at the token budget, or stopped by the
pre-registered gibberish detector. Accuracy collapses first; gibberish
appears only at higher read noise, at about the same value for every
model. Floor-stopped points use the problems they scored.}
\label{fig:failmodes}
\end{figure*}

Accuracy alone can hide how a model fails~\cite{rahman2026math}, so every
autoregressive answer was also classified by how it ended: normally (and
right or wrong), in a repetition loop, at the token budget, or stopped by
the pre-registered gibberish detector, which ends an answer once a small
judge model (SmolLM2-360M) finds the last 128 tokens incoherent (mean
negative log-likelihood above 6 nats; Appendix~\ref{app:eval}).
Figure~\ref{fig:failmodes} follows these shares along the dose curve. At each autoregressive model's cliff point (the first read noise
with $R<0.5$) we compared the rate of normal end-of-sequence endings with
the clean rate. The smaller models fail \emph{loudly}: at its cliff
Qwen3.5-2B ends only \V{cliff.q2.eosr} as many answers normally as when
clean, Qwen3.5-4B \V{cliff.q4.eosr}. \V{cliff.silent.names} fail
\emph{silently}: they still end \V{cliff.q9.eosr} and \V{cliff.q7.eosr} as
many answers normally while retaining \V{cliff.q9.acc} and
\V{cliff.q7.acc} of their accuracy, producing well-formed, terminated,
wrong answers (Appendix Figure~\ref{fig:failure}). Cliff points mix the
failure mode with the depth of the collapse, so as a robustness check
(exploratory) we interpolated the normal-ending rate to the read noise at
which each model retains exactly half of its clean accuracy. At equal
accuracy the ordering holds: Qwen3.5-2B and Qwen3.5-4B end
\V{ra.sil.q2} (95\,\% CI \V{ra.sil.q2.lo}--\V{ra.sil.q2.hi}) and
\V{ra.sil.q4} (\V{ra.sil.q4.lo}--\V{ra.sil.q4.hi}) as many answers
normally as when clean, Qwen3.5-9B and Qwen2.5-7B \V{ra.sil.q9}
(\V{ra.sil.q9.lo}--\V{ra.sil.q9.hi}) and \V{ra.sil.q7}
(\V{ra.sil.q7.lo}--\V{ra.sil.q7.hi}). The gap is smaller than at the
cliff points, but the intervals do not overlap. A deployed analog LLM therefore cannot be monitored by the
form of its output alone.

Gibberish comes last. In every autoregressive model, half of the answers
are stopped as gibberish only at $\sigread=\V{aud.gib.sigma50.lo}$ to
\V{aud.gib.sigma50.hi}$\times10^{-3}$, \V{aud.gib.ratio.lo} to
\V{aud.gib.ratio.hi} times above the model's accuracy threshold $x_{50}$,
and at the cliff point no more than \V{aud.gib.cliffgib.max}\,\% of answers
are gibberish. Between the two, the larger models answer fluently and
wrongly (Qwen3.5-9B at its cliff: \V{aud.gib.q9.cliffwrong}\,\% wrong but
normally ended, \V{aud.gib.q9.cliffgib}\,\% gibberish), while the smaller
ones loop or run to the token budget (Qwen3.5-2B: \V{aud.gib.q2.cliffloop}
and \V{aud.gib.q2.cliffbudget}\,\%). The onset of gibberish lies at nearly
the same read noise for every model, although their accuracy thresholds
differ more than threefold, so gibberish marks where the array is, and the loss of
accuracy marks the model. The survival map shows the practical
consequence (Table~\ref{tab:gib}). Of the \V{aud.gib.map.fail} failing
autoregressive conditions, the detector stops at least half of the answers
in \V{aud.gib.map.caught}, all at stress read noise of $10^{-2}$ and
above, and fewer than a tenth in \V{aud.gib.map.missed}. Those
\V{aud.gib.map.missed} fail through well-formed wrong answers
(\V{aud.gib.map.missed.wrong}), loops (\V{aud.gib.map.missed.loop}) or
runaway answers (\V{aud.gib.map.missed.budget}). A gibberish monitor flags
arrays far beyond any threshold, not the failures that matter in
deployment. The judge's labels are validated by one human rater only, so
these shares are descriptive.

Retention is also task-specific: on sourced SRAM,
Qwen3.5-4B retains \V{ret.q4.sram_src} on GSM8K but
\V{sec.ifeval.q4.sram_src} on IFEval and \V{sec.arc.q4.sram_src} on
ARC-Challenge (Table~\ref{tab:secondary}). A teacher-forced metric does
not hide a collapse of generation, as the pre-registration asked: over the
\V{aud.sec.n} survival-map conditions of the autoregressive models,
ARC-Challenge retention ranks conditions as GSM8K does (Spearman
$\rho=\V{aud.sec.rho.arcgsm}$), and in no condition is one above 0.9 while
the other is below 0.5.

\subsection{Which problems are lost}
\label{sec:items}

\begin{figure}[t]
\centering
\includegraphics[width=\linewidth]{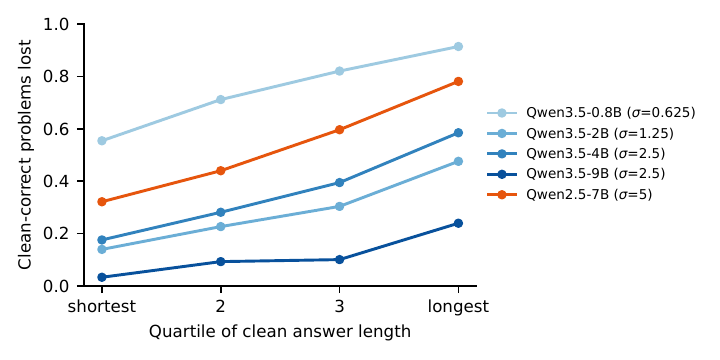}
\caption{Long solutions are lost first. Share of clean-correct problems
answered wrongly, by quartile of clean answer length, at each
autoregressive model's dose point closest to half of clean accuracy
($\sigread$ in $10^{-3}$). Exploratory analysis (Appendix~\ref{app:turnover}).}
\label{fig:fragile}
\end{figure}

A retained fraction near one does not mean that the chip answers the same
problems as the clean model. On the plateau, Qwen3.5-4B, Qwen3.5-9B and
Qwen2.5-7B answer \V{aud.churn.big.lost.lo}--\V{aud.churn.big.lost.hi}\,\%
of the problems they solve when clean wrongly and solve
\V{aud.churn.big.gained.lo}--\V{aud.churn.big.gained.hi}\,\% of those they
fail (Table~\ref{tab:churn}). The noiseless eight-bit twin turns over a similar share
(\V{aud.churn.big.twinlost.lo}--\V{aud.churn.big.twinlost.hi}\,\% and
\V{aud.churn.big.twingained.lo}--\V{aud.churn.big.twingained.hi}\,\%):
greedy decoding flips near-tied problems under any small perturbation. A
paired comparison (exploratory) shows that the match depends on the
technology. On sourced SRAM, the share of clean-solved problems a chip
loses differs from the twin's by \V{ra.tw.sram.lo} to \V{ra.tw.sram.hi}
points, and every 95\,\% interval includes zero, so there the analog chip
is indistinguishable, problem by problem, from an eight-bit digital model.
On sourced FeFET, chips lose \V{ra.tw.fefet.lo}--\V{ra.tw.fefet.hi} points
more than the twin (Qwen3.5-4B \V{ra.tw.q4.fefet},
\V{ra.tw.q4.fefet.lo}--\V{ra.tw.q4.fefet.hi}; Qwen3.5-9B
\V{ra.tw.q9.fefet}, \V{ra.tw.q9.fefet.lo}--\V{ra.tw.q9.fefet.hi};
Qwen2.5-7B \V{ra.tw.q7.fefet}, \V{ra.tw.q7.fefet.lo}--\V{ra.tw.q7.fefet.hi}).
For problems gained, no difference from the twin was detected on either
technology. Below the plateau, losses concentrate on
long solutions (Figure~\ref{fig:fragile}). At $\sigread=5\times10^{-3}$
Qwen2.5-7B loses \V{aud.frag.q7.q1}\,\% of its solved problems in the
shortest quartile of clean answer length and \V{aud.frag.q7.q4}\,\% in
the longest; across the autoregressive models the rank correlation of
length with loss is \V{aud.frag.ar.rho.lo}--\V{aud.frag.ar.rho.hi}, and
the same problems are lost on every chip far more often than independent
chips would give (Qwen2.5-7B \V{aud.frag.q7.allk}\,\% against
\V{aud.frag.q7.expallk}\,\%). Each generated token adds noisy products,
so a long solution gives per-access noise more chances to derail it. The
correlation is descriptive: long solutions are also the harder problems.

\subsection{Placement and energy}
\label{sec:energy}

\paragraph{Which modules to keep digital.} At $\sigread=2.5\times10^{-3}$,
where the all-analog Qwen3.5-2B is at the floor (\V{h3ar.q2.analog}),
keeping the MLP blocks digital raises it to \V{h3a.q2.mlp}
(Figure~\ref{fig:placement}). Per unit of parameter share, the registered
scale of H3a, the answer depends on size: MLP leads in the 0.8B and 2B,
whereas in the 4B and 9B the few full-attention layers lead. Keeping the
4B's full-attention layers digital, \V{share.q4.attn_full}\,\% of its
analog parameters, raises it from \V{h3ar.q4.analog} to
\V{h3ar.q4.attn_full}.

\paragraph{Energy per token (H5).} On a GPU the clean models used
\HSixgpulo--\HSixgpuhi\,J per generated token. For the analog side we
count the operations of each model and charge them with energy constants
from published measurements of analog in-memory chips, converters and
memories (Appendix~\ref{app:energy}). With each model's required converter
resolution, the analog estimate is
\V{en.v.r.mid.lo}--\V{en.v.r.mid.hi}$\times$ lower with mid-range
constants and \V{en.v.r.high.lo}--\V{en.v.r.high.hi}$\times$ with
pessimistic ones (H5 supported for \V{en.v.nsupported} of
\V{en.v.nmodels} decidable models). In a bit-sliced SRAM array with
bit-serial inputs, the layout the SRAM preset implies, it is
\V{en.r.stress.tot.lo}--\V{en.r.stress.tot.hi}$\times$ lower with
mid-range constants and \V{en.r.stress.high.lo}--\V{en.r.stress.high.hi}$\times$
with pessimistic ones (all against total GPU board energy).
The composition matters more than the size: for autoregressive models,
\V{en.v.mem.lo}--\V{en.v.mem.hi}\,\% of the analog energy is memory
traffic of the products that stay digital (attention over the key--value
cache), and the converters only \V{en.v.conv.lo}--\V{en.v.conv.hi}\,\%.
The ratio therefore rests mainly on the memory energy per bit: that
constant alone moves the mid-range ratio from
\V{en.s.emem.high.lo}--\V{en.s.emem.high.hi}$\times$ (commodity DRAM) to
\V{en.s.emem.low.lo}--\V{en.s.emem.low.hi}$\times$ (on-chip SRAM).
The estimate counts only the dynamic energy of converters, arrays, digital
products and memory traffic. In fabricated analog chips these parts take
only \V{en.lit.share.lo}--\V{en.lit.share.hi}\,\% of the energy; the rest
is static power, control, digital processing and interconnect, which we
do not model. If the modelled terms were only \V{en.lit.share.lo}\,\% of
the analog energy, the mid-range ratio would be
\V{en.x.sys.mid.lo}--\V{en.x.sys.mid.hi}$\times$ (exploratory). The ratios
are thus the advantage of the modelled components, not a prediction for a
built system (Appendix~\ref{app:energy}).

\section{Discussion and limitations}
\label{sec:discussion}

\paragraph{Read noise is the parameter to report.} Once converters are
adequate, what separates working from failing arrays is read noise, the
fluctuation drawn at every token and layer and never averaged into a fixed
weight. NORA~\cite{hou2025norav} located LLM sensitivity at the array
boundary; our data agree, and identify read noise as the decisive boundary
quantity. It is also the parameter the device literature documents least:
we found a measured per-access SNR for charge-domain
SRAM~\cite{jia2020sramv} and one PCM chip~\cite{legallo2023hermes}, and none
for FeFET or ReRAM macros, whose sourced values are centres of bracketed
ranges. A survival claim for those technologies is therefore a claim about
an assumed number. The device target of Section~\ref{sec:predict} states
the condition instead: at most \V{ra.tgt.int}--\V{ra.tgt.knee}$\times10^{-3}$
one month after programming for every model of four billion parameters or
more to survive. Array papers should report the noise of
repeated reads of the same product, separately from programming error.

\paragraph{A common currency for mitigation.} Training-free transforms
such as input centring and Hadamard rotation~\cite{karfakis2026retraining}
succeed, in our terms, if they move a model's dose curve to higher read
noise, and the dose curve measures by how much. We did not test
rotation, so this is a prediction. Rahman et
al.~\cite{rahman2026math} found that under static noise output format can
collapse while accuracy is retained; under read noise we also see the
converse, accuracy collapsing behind fluent output. No single metric
certifies an analog LLM, and problem-level comparisons should use the
quantised digital twin, not the full-precision checkpoint, as reference.

\paragraph{Disagreement between chips as a monitor (exploratory).}
Output form does not reveal silent failure, but disagreement between two
noisy runs may. Across \V{ra.mon.n} autoregressive conditions, the share
of problems on which two chips give different answers tracks the loss of
accuracy (Spearman $\rho=\V{ra.mon.rho}$, 95\,\% CI
\V{ra.mon.rho.lo}--\V{ra.mon.rho.hi}). On the plateau
(\V{ra.mon.cells} conditions with $R\ge0.9$, \V{ra.mon.items} answers),
disagreement flags \V{ra.mon.sens}\,\%
(\V{ra.mon.sens.lo}--\V{ra.mon.sens.hi}\,\%) of wrong answers at
\V{ra.mon.spec}\,\% (\V{ra.mon.spec.lo}--\V{ra.mon.spec.hi}\,\%)
specificity: an answer is wrong with probability \V{ra.mon.ppv}
(\V{ra.mon.ppv.lo}--\V{ra.mon.ppv.hi}) when two chips disagree and
\V{ra.mon.npv} when they agree, against a base rate of \V{ra.mon.base}.
The monitor doubles the cost of inference, since every answer is computed
twice. It was analysed after the data were in, and between chips rather
than between re-reads of one chip.

\paragraph{Limitations.} Everything is simulated; the anchors show that
the simulator reproduces two published results, not that its presets
describe a particular array. Read noise is defined relative to the input
norm, so the same $\sigread$ implies different SNRs for different models;
we report both. Programming error in our non-volatile presets may be
smaller than published chips achieve on heavy-tailed LLM weights, so
tolerance to static error is not yet tested at realistic values.
The mean PCM drift exponent of the presets lies at the upper end of
published values~\cite{nandakumar2018pcm,joshi2020accurate}, and the PCM
lifetime result depends on it; we did not vary it. The
comparison of re-reads with different chips (Section~\ref{sec:threshold})
cannot detect a programming-error effect smaller than about
\V{ra.rr.pow.sd} in chip-to-chip standard deviation of accuracy: at that
size its power is \V{ra.rr.pow.p}\,\%, and at \V{ra.rr.pow.sd2} only
\V{ra.rr.pow.p2}\,\% (exploratory simulation); it is also blind to an
accuracy cost shared by all chips. The
primary outcome is one benchmark. The prediction of
Figure~\ref{fig:predict} was not pre-registered. The energy figure is a
component estimate against an untuned GPU at small batch. It leaves out
static power, elementwise operations, interconnect, control and weight
loading, and assumes the whole model is held in arrays, which for a
model of this size takes about \V{en.lit.chips.lo}--\V{en.lit.chips.hi}
chips of a published 64-core design; each of these favours the analog
side. Its constants come from chips at different technology nodes, and the
DAC energy is modelled, not measured (Appendix~\ref{app:energy}). Four registered hypotheses failed (H1, H3b, H3e and the second
half of H4); we take that as evidence that the registration constrained
the analysis.

\paragraph{Future work.} The number of denoising steps may act in
opposite directions under the two kinds of noise. Under static noise, more
steps reduce the loss of a diffusion model~\cite{feng2026dlm}; under noise
drawn afresh at every access, each step adds noisy accesses. We
hypothesise that this, rather than the decoder class, explains why Dream-7B
tolerates less read noise than its autoregressive parent; running it at
fewer steps under per-access noise would test this.

\paragraph{Conclusion.} An unmodified LLM can run on analog in-memory
hardware, in simulation, when the array's per-access read noise lies below
a sharp, model-specific threshold. In an exploratory analysis, that
number, measured on one technology, outperforms a shared SNR threshold at
predicting survival across five technologies and is consistent with the
failure of PCM over a year of drift. Whether FeFET and ReRAM arrays meet it
depends on read noise that has not been measured. The decisive next step is experimental: a measurement of
per-access read noise on a FeFET or ReRAM macro at LLM tile sizes would
place those technologies on Figure~\ref{fig:dose}.

\section*{Data and code availability}
The simulator, the device presets and the code used to run the study are
available at \url{https://github.com/AntonioFariaIPCA/analog-llm-survival}.

\bibliographystyle{IEEEtran}
{\bibliography{refs,refs_v4,refs_rev1}}

\clearpage
\onecolumn
\appendices

\section{Evaluation Details}
\label{app:eval}

\paragraph{Models and data.} Table~\ref{tab:models} lists the seven
checkpoints. All are evaluated on 819 held-out GSM8K test problems that
were never used during development.

\paragraph{Decoding.} Qwen3.5 runs with reasoning off (on for the 4B in H3c
only). All models except Dream-7B are decoded greedily. Dream-7B uses its
authors' protocol (temperature 0.2, top-$p$ 0.95, 512 tokens in 512 steps)
with the same seed in every condition. LLaDA-8B uses 128 steps.

\paragraph{Scoring.} A fixed cascade extracts the final answer, which is
compared numerically with the reference. The token budget is the 99th
percentile of clean answer length plus 32. An answer ends at
end-of-sequence, at the budget, at a repetition loop, or at an incoherence
stop: the mean negative log-likelihood of the last 128 tokens under
SmolLM2-360M~\cite{allal2025smollm2} exceeds 6 nats.

\begin{table}[H]
\caption{Evaluated models: maximum new tokens (budget), clean exact-match
accuracy on the 819 held-out GSM8K problems, and median tile RMS weight
$\Rp$.}
\label{tab:models}
\centering\footnotesize
\fit{\TabModels}
\end{table}

\section{Device Model}
\label{app:device}

\paragraph{Static errors.} Each chip seed draws its own static errors:
quantisation to $b_\mathrm{cell}$ bits with bit slicing, stuck-at faults,
programming error $\mathcal N(0,\sigprog^2\Rp^2)$ and a tile gain
$\gamma_p\sim\mathcal N(1,\kappa^2)$.

\paragraph{Drift.} PCM conductance drifts as $G(t)=G(t_0)(t/t_0)^{-\nu}$
and FeFET loses retention logarithmically. Renormalisation multiplies each
tile by the reciprocal of its mean drift factor. PCM read noise grows as
$\sigread(t)=\sigread(t_0)(t/t_0)^{\bar\nu/2}$.

\paragraph{Presets.} Table~\ref{tab:presets} gives the parameters of each
technology. The stress and sourced presets of a technology differ only in
read noise. Read noise is the only parameter set from a literature survey;
programming error, stuck-at rate, tile-gain spread and drift are the
authors' estimates and were not checked against measurements; the code
lists each value with its confidence.

\begin{table}[H]
\caption{Device presets. $\sigprog$ is in units of tile RMS weight and
$\sigread$ in $10^{-3}$; SNR is computed at the median Qwen2.5-7B tile.
The stress and sourced settings of a technology differ only in read noise.}
\label{tab:presets}
\centering\footnotesize
\fit{\TabPresets}
\end{table}

\section{Replication and Statistics}
\label{app:stats}

\paragraph{Replication.} Headline conditions use five chips; dose and sweep
points use three. A cell stops once it has scored 150 problems that the
clean model answers correctly if at most two of them were right; we class
such cells as failing at the floor. \V{meta.invalid} run records whose
simulator version did not match the registered one were excluded.

\paragraph{Intervals and fits.} We use a hierarchical bootstrap (chips,
then problems) with \V{meta.nboot} resamples, sharing problems between
compared cells. Knees and thresholds are 50\,\% crossings of a
three-parameter logistic, refitted on every resample. Equivalence uses two
one-sided tests~\cite{schuirmann1987tost} with a margin of 10\,\% of clean
accuracy.

\paragraph{Multiplicity.} Benjamini--Hochberg~\cite{benjamini1995fdr} at
$q=0.05$ is applied within each family of difference tests. In H1,
\V{aud.bh.h1.raw} of \V{aud.bh.h1.tests} tests are significant before
correction and \V{aud.bh.h1.bh} after. In H3a with its second question the
counts are \V{aud.bh.h3a.raw} and \V{aud.bh.h3a.bh} of
\V{aud.bh.h3a.tests}; in H3b, \V{aud.bh.h3b.raw} and \V{aud.bh.h3b.bh} of
\V{aud.bh.h3b.tests}. No verdict changes, including H3e. H4 verdicts use
per-comparison TOST without multiplicity correction.

\section{Pre-registration and Hypotheses}
\label{app:hyp}

\paragraph{Phases.} Development used 500 GSM8K test problems; all
confirmatory results use the 819 remaining problems
(Appendix~\ref{app:eval}). Before any confirmatory run, a time-stamped
pre-registration fixed the hypotheses, outcomes, models, data, replication
counts, stopping rules, analysis code and simulator version.

\paragraph{Deviations from the pre-registration.} The 3.8B model used to
reproduce the result of B\"uchel et al.\ (Section~\ref{sec:design}) was
first planned as a confirmatory model; it was kept only for that check,
because those runs had scored the held-out problems. Ageing conditions use
three chips instead of five (five for Qwen3.5-0.8B) and the Dream-7B
converter sweeps two instead of three, to pay for the sourced-noise arm of
H4. A further registered hypothesis, on a training-free mitigation, was
dropped on cost before any of its runs; the energy hypothesis, registered
as H6, is therefore numbered H5 here and is reported as an estimate. A faster simulator build was adopted during the confirmatory
phase after it reproduced finished runs exactly. The prediction of
Section~\ref{sec:predict} and the analyses of Appendix~\ref{app:turnover}
were added after the data were complete and are exploratory.

\paragraph{Outcomes.} We report each registered hypothesis with the verdict
its registered rule gives on the complete confirmatory data.
The primary estimate is a read-noise dose curve per model; its $x_{50}$
values ($\times10^{-3}$) are \V{x50.q08} (0.8B), \V{x50.q2} (2B),
\V{x50.q4} (4B), \V{x50.q9} (9B), \V{x50.q7} (Qwen2.5-7B), \V{x50.dr}
(Dream) and \V{x50.ll} (LLaDA).
\emph{H1} (device error costs less than two bits of either converter) is
not supported as worded: it holds in \V{count.h1.holds} of
\V{count.h1.have} pairs, and two ADC bits cost little
(\V{range.h1.adcloss}). At sourced presets the device loss is below the
cost of two DAC bits in \V{count.h1src.dacsmaller} of \V{count.h1src.have}.
\emph{H2} (analog converter knee within one bit of the digital knee) is
supported for the DAC (\V{count.h2dac.holds} of \V{count.h2dac.total}); the
ADC knee could not be tested.
\emph{H3a} (most sensitive Qwen3.5 module class) depends on size: per
parameter, MLP leads in the 0.8B and 2B and full attention in the 4B and
9B (Appendix~\ref{app:place}).
\emph{H3b} (diffusion decoders retain more) is not supported.
\emph{H3c} (reasoning lowers tolerance) is not informative, because both
arms are at the floor.
\emph{H3e} (halving FeFET read noise restores every model) is not
supported (\V{count.h3e.recovers} of \V{count.h3e.have}).
\emph{H4} (aged equals fresh with renormalisation, not without) gives
equivalence with and without renormalisation on FeFET and no equivalence
on PCM even with it (Appendix~\ref{app:life}).
\emph{H5} (analog energy per token below GPU) is supported, as an
estimate, for \V{en.v.nsupported} of \V{en.v.nmodels} models
(Appendix~\ref{app:energy}).

\section{Survival Map and Dose Curve}
\label{app:survival}

Table~\ref{tab:survival} gives the intervals behind the survival map of
Section~\ref{sec:predict}, and Table~\ref{tab:dose} the FeFET dose curves
behind the thresholds of Section~\ref{sec:threshold}.

\begin{table}[H]
\caption{Retained fraction $R$ (95\,\% interval) one month after
programming at stress (top) and sourced (bottom) presets. Five chips per
cell.}
\label{tab:survival}
\centering\scriptsize
\fit{\TabSurvivalStress}\\[2mm]
\fit{\TabSurvivalSourced}
\end{table}

\begin{table}[H]
\caption{Retained fraction along the read-noise grid on the FeFET preset,
with the 50\,\% and 90\,\% crossings $x_{50}$ and $x_{90}$ (95\,\%
intervals). Three chips per point.}
\label{tab:dose}
\centering\scriptsize
\fit{\TabDose}
\end{table}

\section{Exploratory Prediction}
\label{app:pred}

The prediction of Section~\ref{sec:predict} was declared after all data
were in and is exploratory. Dose-curve point estimates are
interpolated linearly in $\log\sigread$ and held at the end points outside
the measured range. Each condition is read at its $\sigread$ one month
after programming, with PCM multiplied by \V{pcm.growth.mo}. Classes are
compared from point estimates. We exclude the stress FeFET column because
it lies on the dose grid itself, which would make the test circular.
Table~\ref{tab:predict} lists every cell.

\begin{table}[H]
\caption{Predicted / observed retained fraction one month after
programming (exploratory). Bold marks a class mismatch; grey cells
(stress FeFET) are excluded. Misses: \V{pred.misslist}.}
\label{tab:predict}
\centering\scriptsize
\fit{\TabPredict}
\end{table}

\section{Converter Knees}
\label{app:knees}

Table~\ref{tab:knees} gives the bit widths at which retained accuracy
crosses half of clean for the analog chip and its digital twin, which
underlie H2 and Section~\ref{sec:conv}.

\begin{table}[H]
\caption{Converter bit width at which retained accuracy crosses 50\,\% of
clean, for the analog chip and its digital twin, and their difference
(H2).}
\label{tab:knees}
\centering\small
\fit{\TabKnees}
\end{table}

\section{Lifetime}
\label{app:life}

\begin{figure}[H]
\centering
\includegraphics[width=0.85\linewidth]{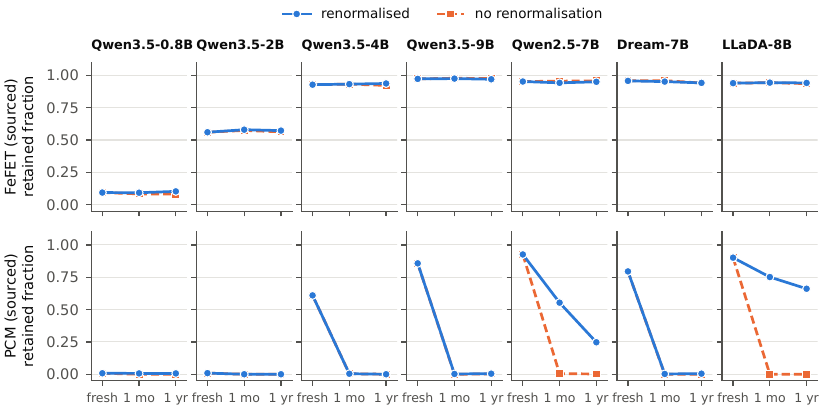}
\caption{Retained fraction fresh, after one month and after one year, with
and without per-tile renormalisation, at sourced presets. Three chips per
point (five for Qwen3.5-0.8B).}
\label{fig:lifetime}
\end{figure}

Drift costs little on FeFET with or without renormalisation; on PCM, aged
accuracy stays below fresh even with it (Figure~\ref{fig:lifetime}). Table~\ref{tab:h4} gives the equivalence
verdicts of H4.

\begin{table}[H]
\caption{Retained fraction fresh and aged at sourced presets (H4).
Against fresh: $=$ equivalent within 10\,\% of clean, $\neq$ different,
? undetermined, fl.\ both at the floor.}
\label{tab:h4}
\centering\scriptsize
\fit{\TabLifetimeSourced}
\end{table}

\section{Failure Modes}
\label{app:fail}

\begin{figure}[H]
\centering
\includegraphics[width=0.85\linewidth]{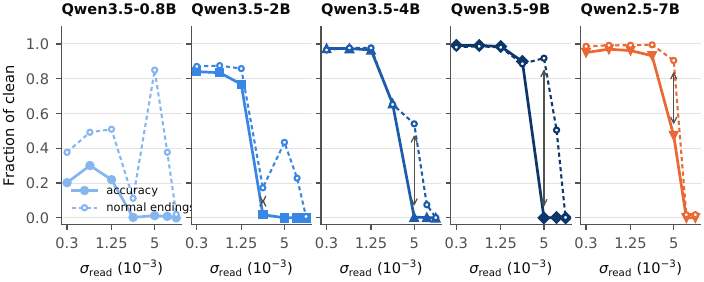}
\caption{Retained fraction (solid) and end-of-sequence rate relative to
clean (dashed) along the FeFET dose grid for the autoregressive models.
Arrows mark cliff points, where answers still end normally while accuracy
has collapsed.}
\label{fig:failure}
\end{figure}

Figure~\ref{fig:failure} follows accuracy and the end-of-sequence rate
along the dose grid for the autoregressive models, and
Table~\ref{tab:gib} gives the share of answers stopped as gibberish on the
survival map.

\begin{table}[H]
\caption{Share of answers stopped as gibberish (\%) one month after
programming, all chips. Diffusion models have no gibberish stop.}
\label{tab:gib}
\centering\small
\fit{\TabGibberish}
\end{table}

\section{Turnover and Fragile Problems}
\label{app:turnover}

These analyses were declared after the confirmatory data were complete
and are exploratory; no verdict rests on them. We rebuild every cell from
the individual answers of the confirmatory runs and require each
survival-map cell to reproduce its reported retained fraction. An independent reimplementation
reproduced every number.

\paragraph{Turnover.} \emph{Lost} is the share of (chip, problem) pairs
answered wrongly among problems the clean run solves; \emph{gained} is the
share answered correctly among those it fails (Table~\ref{tab:churn}). The
noiseless eight-bit twin is a single run.

\paragraph{Fragility.} For each model we take the dose point whose retained
fraction is closest to 0.5 with at least three chips and split problems
into quartiles of clean answer length (Table~\ref{tab:fragile}). Dream-7B
is excluded because its clean run is one sampled draw; LLaDA-8B answers
have nearly fixed length.

\paragraph{H3a, second question.} Table~\ref{tab:h3aii} compares Qwen2.5-7B
and Qwen3.5-9B on the problems all four cells scored, a 160-problem prefix
at which Qwen3.5-9B stopped at the floor.

\begin{table}[H]
\caption{Problem-level turnover (\%) at sourced presets, five chips pooled:
clean-correct problems answered wrongly (lost) and clean-wrong problems
answered correctly (gained). The noiseless eight-bit twin is one run.
Exploratory.}
\label{tab:churn}
\centering\small
\fit{\TabChurn}
\end{table}

\begin{table}[H]
\caption{Loss at each model's dose point closest to $R=0.5$, in the
shortest and longest quartile of clean answer length, with Spearman
$\rho$, the dispersion index across chips (1 for independent identical
chips) and the share lost on every chip, observed / independent.
Exploratory.}
\label{tab:fragile}
\centering\small
\fit{\TabFragile}
\end{table}

\begin{table}[H]
\caption{Retained fraction of Qwen2.5-7B and Qwen3.5-9B at matched preset
and their difference (95\,\% interval) on the 160-problem prefix that all
four cells scored (H3a, second question).}
\label{tab:h3aii}
\centering\small
\TabHThreeaii
\end{table}

\section{Module Placement}
\label{app:place}

\begin{figure}[H]
\centering
\includegraphics[width=0.75\linewidth]{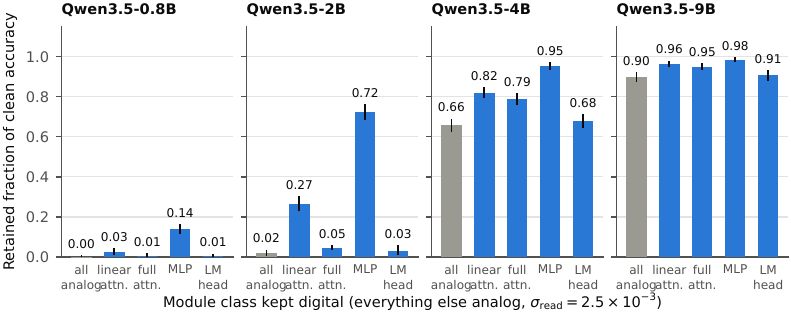}
\caption{Qwen3.5 retained fraction at $\sigread=2.5\times10^{-3}$ with
everything analog (grey) and with one module class kept digital (blue).
Five chips; bars show 95\,\% intervals.}
\label{fig:placement}
\end{figure}

Figure~\ref{fig:placement} and Table~\ref{tab:placement} keep one module
class digital at a time with everything else analog, at
$\sigread=2.5\times10^{-3}$.

\begin{table}[H]
\caption{Retained fraction with one module class kept digital at
$\sigread=2.5\times10^{-3}$, the class's parameter share, and recovery
per unit share (H3a).}
\label{tab:placement}
\centering\small
\fit{\TabPlacement}
\end{table}

\section{Secondary Tasks}
\label{app:secondary}

Table~\ref{tab:secondary} repeats the survival map on IFEval and
ARC-Challenge alongside GSM8K.

\begin{table}[H]
\caption{Retained fraction on GSM8K, IFEval and ARC-Challenge (above
chance) one month after programming.}
\label{tab:secondary}
\centering\scriptsize
\fit{\TabSecondary}
\end{table}

\section{Energy Model}
\label{app:energy}

\paragraph{Scope.} The energy result is an estimate. It compares measured
GPU board energy with a component model of analog energy, both per
generated token on the same \HSixnitems{} held-out problems. Of the
\V{en.nprobed} models measured, \V{en.v.nmodels} have a converter
specification; LLaDA-8B never reaches 90\,\% of clean accuracy in a
converter sweep and has none. Table~\ref{tab:energy} lists every
constant and assumption, its source, what it leaves out and which way it
moves the ratio. All ratios below use total GPU board energy unless stated.

\paragraph{Analog estimate.} An instrumented pass of the clean model counts,
for every linear layer that runs on analog tiles, the multiply--accumulates
$N_\mathrm{MAC}$, one DAC conversion per input element $N_\mathrm{DAC}$,
and one ADC conversion per column, per 256-row tile and per input vector
$N_\mathrm{ADC}$. Every other matrix product is digital: attention over
the key--value cache and the linear-attention state. We count its
multiply--accumulates $N_\mathrm{dig}$ and the bytes $B$ of its input
operands in bf16, each charged once per use. With $T$ generated tokens and
prompt processing included in the counts,
\begin{align*}
E_\mathrm{tok}=\tfrac{1}{T}\big[\,&s\,N_\mathrm{ADC}F_W2^{b_\mathrm{ADC}}
+s\,N_\mathrm{DAC}e_\mathrm{DAC}2^{b_\mathrm{DAC}}+s\,N_\mathrm{MAC}e_\mathrm{MAC}\\
&+N_\mathrm{dig}e_\mathrm{dig}+8B\,e_\mathrm{mem}\big],
\end{align*}
where $s$ is the number of weight slices ($s=1$ for the SRAM preset that
sets the specification of every decided model) and $b_\mathrm{DAC}$,
$b_\mathrm{ADC}$ are the smallest resolutions at which the model keeps at
least 90\,\% of clean accuracy at that and every higher point of its DAC
and ADC sweeps. H5 is supported for a model when the estimate at the mid
constants is below its GPU energy per token; we also require it at the
high constants.

\paragraph{Constants.} Each constant has a low, a mid and a high value
taken from published measurements (Table~\ref{tab:energy}). The low value
is the best measured figure we found, the mid value a measured
representative one and the high value a measured pessimistic one or an
upper bound derived from a measured chip. The analog constants come from
in-memory computing chips at 65, 16 and 14\,nm~\cite{jia2020sramv,
jia2021isscc,khaddam2022hermescore,ambrogio2023analog} and from the
converter survey~\cite{murmann2024adcsurvey}; the digital and memory
constants from a 7\,nm accelerator study~\cite{jouppi2021tpuv4i}, an HBM2
study~\cite{oconnor2017fgdram} and Horowitz~\cite{horowitz2014energy}.
Where a paper gives energy per column, per inner product or per operation,
we divided by the stated rows, products, or two operations per
multiply--accumulate. No measured DAC energy in absolute units was found,
so $e_\mathrm{DAC}$ comes from a model validated against fabricated
chips~\cite{sun2023aimcdimc}. No analog chip at the 7\,nm node of the
digital constants publishes component energies, so the analog and digital
constants come from different nodes. The mid memory energy is that of
HBM2, because the key--value cache does not fit on chip: Qwen2.5-7B stores
\V{en.kv.bytes} bytes per token in bf16, so one answer of a thousand
tokens already exceeds the on-chip cache of the GPU we measured.

\paragraph{GPU measurement.} NVML reads the board energy of one exclusive
\V{en.gpu.name} card around generation; model loading is excluded. The
clean bf16 model runs in the study's own decoding loop at its batch sizes
(\V{en.gpu.bs.lo}--\V{en.gpu.bs.hi}). The board figure includes HBM and
idle power: idle draw was \V{en.gpu.idlew.lo}--\V{en.gpu.idlew.hi}\,W,
\V{en.gpu.idleshare.lo}--\V{en.gpu.idleshare.hi}\,\% of the energy. It
excludes the host processor and memory, power conversion and cooling. The
baseline is not tuned: no serving engine, no low-precision weights, small
batches. A tuned baseline on a newer GPU would use less energy per token;
we did not measure how much.

\begin{table}[H]
\caption{Constants and assumptions of the energy estimate. Values are
low/mid/high where three are given. m: measured; d: derived from a
measured chip; mod: modelled. Bias: direction in which the assumption
moves the GPU-to-analog ratio (``analog'': raises it). Sensitivity: range
over the \V{en.v.nmodels} decided models of the ratio with total GPU
energy when only this item changes from the mid case
(\V{en.v.r.mid.lo}--\V{en.v.r.mid.hi}$\times$); exploratory.}
\label{tab:energy}
\centering\scriptsize
\renewcommand{\arraystretch}{1.15}
\begin{tabular}{@{}>{\raggedright\arraybackslash}p{0.11\linewidth}>{\raggedright\arraybackslash}p{0.15\linewidth}>{\raggedright\arraybackslash}p{0.22\linewidth}>{\raggedright\arraybackslash}p{0.15\linewidth}>{\raggedright\arraybackslash}p{0.06\linewidth}>{\raggedright\arraybackslash}p{0.17\linewidth}@{}}
\toprule
Assumption & Value used & Source & Left out & Bias & Sensitivity \\
\midrule
ADC energy & $F_W2^{b}$ per conversion; $F_W$ = \V{en.c.fomw.low}/\V{en.c.fomw.mid}/\V{en.c.fomw.high}\,fJ
 & low: best 5--8-bit-class converter in the survey (m)~\cite{murmann2024adcsurvey}; mid: 8-bit column ADC of an SRAM in-memory chip (d)~\cite{jia2020sramv}; high: whole PCM core energy charged to its ADCs, an upper bound (d)~\cite{khaddam2022hermescore}
 & effective versus nominal bits; speed dependence; references, sample-and-hold
 & neutral & low: \V{en.s.fomw.low.lo}--\V{en.s.fomw.low.hi}$\times$; high: \V{en.s.fomw.high.lo}--\V{en.s.fomw.high.hi}$\times$ \\
Array layout & one multiply and one conversion per weight, per column, per 256-row tile
 & simulator periphery
 & bit slicing of SRAM weights; bit-serial inputs; reference or offset columns
 & analog & bit-sliced SRAM with bit-serial inputs: mid \V{en.r.stress.tot.lo}--\V{en.r.stress.tot.hi}$\times$, high \V{en.r.stress.high.lo}--\V{en.r.stress.high.hi}$\times$ \\
Converter resolution & smallest DAC and ADC bits keeping 90\,\% of clean, each from its own sweep
 & converter sweeps, 2--3 chips per point
 & joint test of the two resolutions; uncertainty of the point estimate
 & analog & DAC 8 / ADC 10 instead: mid \V{en.r.mid.anchor.lo}--\V{en.r.mid.anchor.hi}$\times$, high \V{en.r.high.anchor.lo}--\V{en.r.high.anchor.hi}$\times$ \\
DAC energy & $e_\mathrm{DAC}2^{b}$ per input; $e_\mathrm{DAC}$ = \V{en.c.edac.low}/\V{en.c.edac.mid}/\V{en.c.edac.high}\,fJ
 & model of row drivers (mod)~\cite{sun2023aimcdimc}; low = mid, no measured value found
 & measured chips show row drivers drawing more than the ADCs
 & analog & none: at most \V{en.v.dacmax}\,\% of the estimate \\
Array energy & $e_\mathrm{MAC}$ = \V{en.c.emac.low}/\V{en.c.emac.mid}/\V{en.c.emac.high}\,fJ per multiply
 & low: binary product, SRAM (d)~\cite{jia2020sramv}; mid: 4-bit product, SRAM (d)~\cite{jia2021isscc}; high: PCM tile at its peak efficiency (d)~\cite{ambrogio2023analog}
 & 8-bit products cost more than the 4-bit mid value
 & analog & low: \V{en.s.emac.low.lo}--\V{en.s.emac.low.hi}$\times$; high: \V{en.s.emac.high.lo}--\V{en.s.emac.high.hi}$\times$ \\
Digital products & $e_\mathrm{dig}$ = \V{en.c.edig.low}/\V{en.c.edig.mid}/\V{en.c.edig.high}\,pJ per multiply--accumulate
 & low: bf16 at 7\,nm; mid: bf16 multiply, fp32 add at 7\,nm (m)~\cite{jouppi2021tpuv4i}; high: fp16 at 45\,nm (m)~\cite{horowitz2014energy}
 & elementwise operations (normalisation, activation, softmax, rotary embedding, sampling)
 & analog & low: \V{en.s.edig.low.lo}--\V{en.s.edig.low.hi}$\times$; high: \V{en.s.edig.high.lo}--\V{en.s.edig.high.hi}$\times$ \\
Memory traffic & $8B\,e_\mathrm{mem}$; $e_\mathrm{mem}$ = \V{en.c.emem.low}/\V{en.c.emem.mid}/\V{en.c.emem.high}\,pJ/bit
 & low: 1\,MB SRAM at 7\,nm (d)~\cite{jouppi2021tpuv4i}; mid: HBM2 (m)~\cite{oconnor2017fgdram}; high: DDR3/4 (d)~\cite{jouppi2021tpuv4i}
 & reuse in caches; writes (key--value append); inputs and outputs of the analog tiles
 & mixed & low: \V{en.s.emem.low.lo}--\V{en.s.emem.low.hi}$\times$; high: \V{en.s.emem.high.lo}--\V{en.s.emem.high.hi}$\times$ \\
Key--value cache & bf16, digital, charged at $e_\mathrm{mem}$
 & study design
 & lower-precision or analog storage
 & GPU & -- \\
Weights & all analog weights resident in arrays; no weight traffic
 & model assumption
 & programming, loading, refresh; leakage of weight storage; capacity beyond one chip
 & analog & not quantified \\
Periphery and static power & zero
 & model assumption
 & leakage, clock, control, partial-sum accumulation, per-tile scaling and renormalisation, ADC reference, interconnect
 & analog & if modelled terms are \V{en.lit.share.lo}\,\% of the energy: mid \V{en.x.sys.mid.lo}--\V{en.x.sys.mid.hi}$\times$, high \V{en.x.sys.high.lo}--\V{en.x.sys.high.hi}$\times$ \\
GPU idle power & included in the GPU figure
 & NVML board energy
 & --
 & analog & above idle: mid \V{en.r.mid.ai.lo}--\V{en.r.mid.ai.hi}$\times$, high \V{en.r.high.ai.lo}--\V{en.r.high.ai.hi}$\times$ \\
GPU baseline & \V{en.gpu.name}, bf16, batch \V{en.gpu.bs.lo}--\V{en.gpu.bs.hi}, study decoding loop
 & measured
 & host, power conversion, cooling; serving optimisations
 & analog & not measured \\
Normalisation & per generated token; prompt included on both sides; same tokens in both passes
 & measured
 & --
 & neutral & -- \\
\bottomrule
\end{tabular}
\end{table}

\paragraph{What the estimate leaves out.} The analog figure is the dynamic
energy of five components. It omits static and leakage power, including
that of holding the weights; clock, control and sequencing; accumulation
of partial sums across tiles; per-tile scaling, renormalisation and the
ADC reference; elementwise operations; interconnect within and between
chips; and programming or loading the weights. In the fabricated analog
chips that publish an energy breakdown, the array and its converters take
only \V{en.lit.share.lo}--\V{en.lit.share.hi}\,\% of the chip or system
energy~\cite{ambrogio2023analog,jia2020sramv,jia2021isscc}; the rest goes
to exactly these omitted parts. The estimate also assumes the whole model
is held in arrays: at the capacity of a 64-core PCM chip~\cite{legallo2023hermes},
a model of seven to eight billion weights needs about
\V{en.lit.chips.lo}--\V{en.lit.chips.hi} chips, and the traffic between
them is not modelled. The GPU figure contains the counterpart of each of
these, idle power included. Every omission therefore raises the ratio. Two
assumptions work the other way: every digital operand byte is charged at
the memory energy on every use, and the key--value cache is held in bf16.

\paragraph{How to read the ratio.} The ratios are the advantage of the
modelled components at measured constants, not a prediction for a built
system. A reader comparing them with a real accelerator should keep four
points in mind. First, the omitted parts above are not small; if the
modelled terms were only \V{en.lit.share.lo}\,\% of the analog energy, as
in the most complete measured system, the mid ratio would be
\V{en.x.sys.mid.lo}--\V{en.x.sys.mid.hi}$\times$ and the high ratio
\V{en.x.sys.high.lo}--\V{en.x.sys.high.hi}$\times$ (exploratory). Second,
the result rests on memory: for the autoregressive models the analog
estimate is \V{en.v.mem.lo}--\V{en.v.mem.hi}\,\% memory traffic of the
products that stay digital, so the comparison is mostly one of memory
technology. Third, the GPU baseline is untuned and includes its idle draw.
Fourth, the constants mix technology nodes, and the DAC term is modelled,
not measured.

\paragraph{Which assumptions matter (exploratory).} One constant governs
the result. Moving the memory energy per bit alone, from on-chip SRAM to
DRAM, moves the ratio from \V{en.s.emem.low.lo}--\V{en.s.emem.low.hi}$\times$
to \V{en.s.emem.high.lo}--\V{en.s.emem.high.hi}$\times$. No other constant,
moved alone across its range, takes the ratio below \V{en.s.other.min}$\times$.
Dream-7B differs: at mid constants its estimate is
\V{en.dream.mac.mid}\,\% array energy, \V{en.dream.dig.mid}\,\% digital
products and \V{en.dream.mem.mid}\,\% memory traffic, so its ratio is the
most sensitive to $e_\mathrm{MAC}$ and to the converter resolution.

The array layout matters next. The SRAM preset stores each weight as
digital bits, and an SRAM array of that kind holds one bit per cell and
receives its inputs bit by bit. Each multi-bit product then becomes
$8b_\mathrm{DAC}$ binary products, each with its own ADC conversion and a
one-bit input drive. Charging these at the measured energy of a binary
product (\V{en.c.emac.low}\,fJ) and the rest at mid constants gives
\V{en.r.stress.tot.lo}--\V{en.r.stress.tot.hi}$\times$; with the high ADC,
digital and memory constants, \V{en.r.stress.high.lo}--\V{en.r.stress.high.hi}$\times$.

Last, the model charges nothing for moving the inputs and outputs of the
analog tiles. Charged at on-chip SRAM energy, with $b_\mathrm{DAC}$ bits
per input and $b_\mathrm{ADC}$ bits per output, they add at most
\V{en.x.io.sram.ar}\,\% to the mid estimate of the autoregressive models
and \V{en.x.io.sram.dream}\,\% for Dream-7B. Charged at the memory energy
of each case, as if every tile input and output went through that memory,
the ratio falls to \V{en.x.io.mid.lo}--\V{en.x.io.mid.hi}$\times$ (mid)
and \V{en.x.io.high.lo}--\V{en.x.io.high.hi}$\times$ (high).

\end{document}